\documentclass[letterpaper,twocolumn,10pt]{article}
\usepackage{usenix-2020-09}

\usepackage[extreme,leading=normal,margins=normal]{savetrees}

\usepackage{amssymb}
\usepackage{float}
\usepackage[nolist,nohyperlinks]{acronym}
\usepackage[linesnumbered,ruled,vlined]{algorithm2e}
\usepackage{amsmath}
\usepackage{booktabs}			
\usepackage{cite}			
\usepackage[T1]{fontenc}		
\usepackage{graphicx}
\usepackage{hyperref}
\usepackage[capitalise]{cleveref}
\usepackage[utf8]{inputenc}		
\usepackage{listings}
\usepackage{multirow}
\usepackage{xspace}
\usepackage{xurl}			
\usepackage{caption}
\usepackage{subcaption}
\usepackage{tikz}

\graphicspath{{Figures/}}

\usepackage{fmtcount}

\newcommand{\para}[1]{\paragraph{#1}}

\newcommand{\scode}[1]{{\small \texttt{#1}}}

\newcommand{\ignore}[1]{}
\newcommand{\shortversion}[1]{}
\newcommand{\forspace}[1]{}

\newcommand{\CiteUs}[1]{}

\newcommand{\TODO}[1]{{\textcolor{red}{[\textbf{TODO:} #1]}}}

\newcommand{\red}[1]{\textcolor{red}{#1}}

\def\addauthnote#1#2{%
	\expandafter\def\csname#1\endcsname##1{%
		\todo[size=\footnotesize,color=#2,inline]
			{\textbf{\underline{\texttt{#1}}:} ##1}\xspace}
   \expandafter\def\csname#1li\endcsname##1{%
		\todo[size=\footnotesize,color=#2,inline,inlinewidth=5cm, noinlinepar]
			{\textbf{\underline{\texttt{#1}}:} ##1}\xspace}
    	\expandafter\def\csname#1Res\endcsname##1{%
		\todo[size=\footnotesize,color=gray,inline]
			{\textbf{\underline{[Resolved] \texttt{#1}}:} ##1}\xspace}
}

\newcommand{\Stat}[1]{#1\xspace}

\newcommand*\circled[1]{{\scriptsize\tikz[baseline=(char.base)]{
            \node[shape=circle,draw,scale=1.2,inner sep=1pt] (char) {#1};}}}

\usepackage{caption}
\usepackage{etoolbox}
\AtEndEnvironment{figure}{\vskip -5pt}%

\newcommand{\sys}[0]{\textsc{GSP}\xspace}  
\def\ptitle{Transforming the Cloud into a Planet-Scale Computer Without Regional Boundaries}
\def\pkeywords{}

\hypersetup{
	colorlinks	= true,
	citecolor	= {red!70!black},
	filecolor	= black,
	linkcolor	= {green!70!black},
	urlcolor	= {blue!70!black},
	pagebackref	= false,
	pdftitle	= {\ptitle},
	pdfkeywords	= {\pkeywords}
}
\definecolor{codegreen}{rgb}{0,0.6,0}
\definecolor{codepurple}{rgb}{0.58,0,0.82}
\lstdefinestyle{cppstyle}{
    language=C++,
    basicstyle=\footnotesize,
    backgroundcolor=\color{black!5},   
    commentstyle=\color{codegreen},
    keywordstyle=\color{magenta},
    numberstyle=\tiny\color{codegray},
    stringstyle=\color{codepurple},
    identifierstyle=\ttfamily,
    frame=single
}
\newcommand{\IPNextNS}{MLInfer}
\newcommand{\IPNext}{\IPNextNS\xspace}
\newcommand{\LaserNS}{KVStore}
\newcommand{\Laser}{\LaserNS\xspace}
\newcommand{\Lasers}{\LaserNS 's\xspace}
\newcommand{\GalileoNS}{GraphIndex}
\newcommand{\Galileo}{\GalileoNS\xspace}
\newcommand{\SMNS}{Stateful Service Controller}
\newcommand{\SM}{\SMNS\xspace}
\newcommand{\rebalancerNS}{Fast Optimizer}
\newcommand{\rebalancer}{\rebalancerNS\xspace}

\newcommand{\meta}{our company\xspace}
\newcommand{\metas}{our company's\xspace}
\newcommand{\Metas}{Our company's\xspace}

\newcommand{\costNS}{\red{cost}}

\newcommand{\costs}{\costNS s\xspace}
\newcommand{\HWUtilNS}{hardware cost\xspace}

\newcommand{\NVD}{NVIDIA\xspace}

\usepackage{enumitem}
\setlist[enumerate,1]{itemsep=0pt, topsep=1pt, leftmargin=12pt}
\setlist[itemize]{itemsep=0pt, topsep=1pt, leftmargin=8pt}

\usepackage{titlesec}
\titlespacing*{\section}{0pt}{0.7\baselineskip}{.4\baselineskip}
\titlespacing*{\subsection}{0pt}{0.5\baselineskip}{.3\baselineskip}
\titlespacing*{\subsubsection}{0pt}{0.4\baselineskip}{.3\baselineskip}
\renewcommand{\paragraph}[1]{\vspace{.20em} \noindent\textbf{#1}\hspace{0.1em}}

\newcommand\ReviewedPPlans{\Stat{$200,000$}}

\newcommand\figshrink{0.7}

\newcommand\tabshrinkMore{0.65}

\newcounter{Servers}
\newcommand*{\AddServers}[1]{\addtocounter{Servers}{#1}}

\newcounter{Tenants}
\newcommand*{\AddTenants}[1]{\addtocounter{Tenants}{#1}}

\newcommand{\MySQLServers}{365000}
\AddServers{\MySQLServers} 
\newcommand{\MySQLTenants}{240000}
\AddTenants{\MySQLTenants} 

\newcommand{\LaserServers}{80000}
\AddServers{\LaserServers} 
\newcommand{\LaserTenants}{20000}
\AddTenants{\LaserTenants} 

\newcommand{\GalileoServers}{38000}
\AddServers{\GalileoServers} 
\newcommand{\GalileoTenants}{5000}
\AddTenants{\GalileoTenants}

\newcommand{\IPNEXTTenants}{11000}
\AddTenants{\IPNEXTTenants}

\begin{acronym}
\acro{ADT}{abstract data type}
\acro{AEG}{automatic exploit generation}
\acro{API}{application programming interface}
\acro{AST}{abstract syntax tree}
\acro{BOF}{buffer over flow}
\acro{CICD}{continuous integration and continues deployment}
\acro{CSA}{change set analysis}
\acro{DCL}{Dominating Change Locations}
\acro{DR}{disaster readiness}
\acro{FCS}{frontier change sets}
\acro{IR}{intermediate representation}
\acro{JIT}{just-in-time}
\acro{JS}{JavaScript}
\acro{LOC}{line of code}
\acro{MVE}{multi variant execution}
\acro{OS}{operating system}
\acro{OSS}{open source software}
\acro{POC}{proof of concept}
\acro{PR}{pull request}
\acro{RPS}{requests per second}
\acro{SLO}{service-level objective}
\acro{SOTA}{state-of-the-art}
\acro{STD}{standard deviation}
\acro{SSA}{static single assignment}

\acro{CDG}{class-def-graph}
\end{acronym}

\newcommand\DR{\ac{DR}\xspace}

\acrodefplural{ADT}[ADTs]{abstract data types}
\acrodefplural{API}[APIs]{application programming interfaces}
\acrodefplural{AST}[ASTs]{abstract syntax trees}
\acrodefplural{BOF}[BOFs]{buffer over flows}
\acrodefplural{LOC}[LOC]{lines of code}
\acrodefplural{OS}[OSs]{operating systems}
\acrodefplural{PR}[PRs]{pull requests}
\acrodefplural{STD}[STDs]{standard deviations}

\makeatletter
\AtBeginDocument
 {
   \def\ltx@label#1{\cref@label{#1}}%
   \def\label@in@display@noarg#1{\cref@old@label@in@display{#1}}%
\def\label@in@mmeasure@noarg#1{%
    \begingroup%
      \measuring@false%
      \cref@old@label@in@display{#1}%
    \endgroup}%
 } 
\makeatother

\ignore{
\usepackage{fancyhdr}
\pagestyle{fancy}

\fancyhf{} 
\fancyfoot[C]{Page \thepage \hspace{1pt} of 12}
\fancyhead{}}

\begin{document}

\date{}

\title{\Large \bf \ptitle}

\author{
Gerald Guo, Yaniv David, Marius Eriksen, Yubin Duan,
Yatpang Cheung, Xiahe Liu, Mirza Sikander, \\ Abhilash Mysore Somashekar, 
Vishal Sahu, Jiang Wan, Thawan Kooburat, Omer Sunercan, Biren Damani,  \\
Narayana Mahankali, Vijay Menon, Nitesh Kant, and Chunqiang Tang \\
~\\
Meta Platforms \\
}

\maketitle

\begin{abstract}

Both public clouds and our hyperscale private cloud have evolved into complex infrastructures with millions of servers spanning numerous global datacenter regions. Leaving users to manage the complexity of deploying global services across regions incurs significant operational toil and often leads to suboptimal outcomes. Users must carefully select region locations for service deployment to meet latency SLOs, determine the right number of service replicas to satisfy throughput SLOs, and balance these SLOs against hardware costs. Additionally, they must configure global traffic routing to align with service deployments, ensure disaster preparedness, and choose optimal hardware types. To eliminate these manual burdens, we introduce the \emph{Global Service Placer} (GSP), which autonomously places services across global regions while optimizing hardware usage. GSP currently manages diverse services across more than half a million servers and O(100,000) GPUs. GSP-managed ML inference models achieve a median GPU savings of 41\%.

\end{abstract}

\section{Introduction}

Public cloud providers such as AWS, Azure, and GCP, along with our hyperscale private cloud, operate millions of servers spread across tens of datacenter regions. While geo-distribution is necessary to scale the cloud, it complicates the deployment of global services. In this paper, we use the term \emph{service} to refer to diverse workloads such as SQL databases, stateless microservices, and ML inference models.

\begin{figure}[b!]
\vspace{-1em}
    \centering
    \includegraphics[keepaspectratio,width=.95\columnwidth]{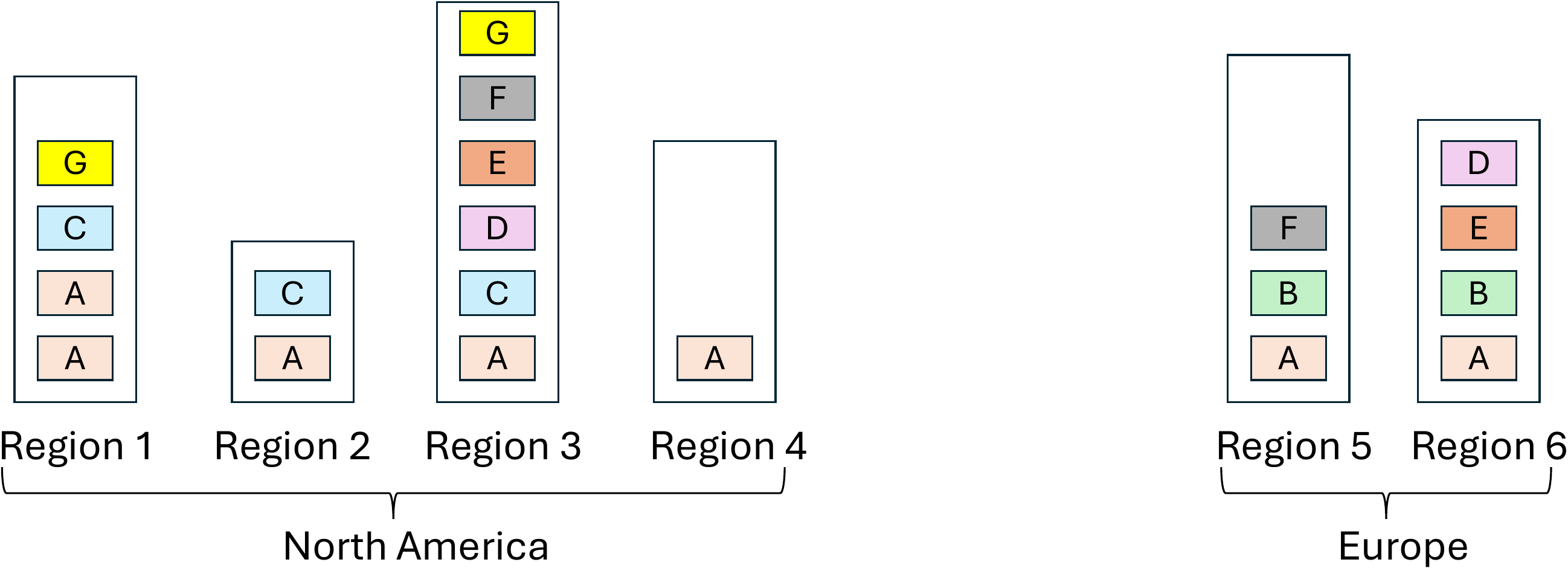}
    \caption{Example of placing ML models across regions. The white-space headroom in a region indicating unused hardware.}
    \label{fig:placement}
\end{figure}

We illustrate the challenges of global service placement through the example in \cref{fig:placement}, which shows ML inference models A--G deployed across datacenter regions 1--6.

\paragraph{Balancing SLOs and \HWUtilNS.}  
The location and number of service replicas must balance the service-level objectives (SLOs) against \HWUtilNS. In this example, Model A is deployed in every region, with two replicas in Region 1, while other models are deployed in fewer regions with fewer replicas. The difference is due to varying SLOs and user traffic patterns.

\paragraph{Changing workloads and hardware supplies.} Service placement must adapt to changes in workloads and hardware supplies. For instance, if the product feature using Model C gains popularity in Europe, one of Model C's replicas should be migrated there. Similarly, if many servers in Region 1 are decommissioned due to a hardware refresh, some models hosted there must be relocated to other regions.

\paragraph{Interplay between RPC traffic and service placement.} 
If we optimize RPC routing solely based on network latency, RPC traffic for Model C from Regions 4, 5, and 6 will all be routed to Region 3 alone, causing uneven load across Regions 1--3. This highlights the need for traffic routing and service placement to account for each other.

\paragraph{Disaster preparation.} In \cref{fig:placement}, Region 3 has the highest load and lacks spare capacity. If Region 2 fails, some of its traffic will shift to Region 3 due to proximity, potentially overloading it. Therefore, we must ensure service performance not only under steady-state conditions but also during regional outages. 

\paragraph{Hardware heterogeneity.} The availability of different GPU types varies across regions~\cite{cloud-hardware-variance}. The performance of models scales differently across GPU types, thus each model should be allocated to the regions with the best-matching GPUs.

These examples highlight the challenges of managing services across regions. About 96\% of our company's~O(10,000) services are deployed across regions, underscoring the prevalence of this issue.
Next, we present our vision for addressing it.

\subsection{\hspace{-.8em} Planet-Scale Computer without Regional Boundaries}

Our vision is to eliminate regional boundaries and transform the cloud into an autonomous, planet-scale computer. In this vision, users deploy their services by specifying only high-level intents, leaving all operational details to the cloud. The cloud autonomously chooses regions, determines the right number of service replicas, selects optimal hardware, configures traffic routing, and constructs disaster preparation plans.

However, attempting to realize the full vision of a planet-scale computer as a monolithic system would likely fail due to its overwhelming complexity. Instead, we broke the problem down into several components, such as cross-datacenter cluster management~\cite{twine} and global service mesh~\cite{servicerouter}. These components were developed as standalone cloud-management systems and deployed independently over the past decade, delivering immediate value along the way. Finally, we introduced the \emph{Global Service Placer} (GSP) to unify them into a cohesive solution that brings the vision to life. GSP uses constrained optimization to generate deployment plans, and then orchestrates other cloud-management systems to execute them.

\sys has been in production in \metas hyperscale private cloud for three years, managing diverse services across approximately half a million servers and O(100,000) GPUs. It delivers three key benefits:
(1)~It fully automates service placement, freeing cloud users from operational toil. 
(2)~It reduces hardware usage, e.g., achieving a median GPU savings of 41\% for GSP-managed ML inference model.
(3)~It improves service quality, e.g., reducing RPC overload errors by a median of 23\% for the most heavily loaded services.

\paragraph{Contributions.} We make the following contributions:
\begin{itemize}

\item \textbf{Vision}: We envision an autonomous cloud without regional boundaries, freeing users from operational toil, reducing hardware usage, and improving service quality.

\item \textbf{Novelty}:
GSP uses a unified framework to jointly optimize global service placement, traffic routing, disaster preparedness, and hardware selection. In contrast, none of the prior solutions
\cite{agarwal_volley_2010, rossi_geo-distributed_2020,rossi_elastic_2019, tamiru_mck8s_2021, choudhury_mast_2024, yugong, stoica2021cloud, wu_spanstore_2013, ardekani_self-configurable_2014, li2012making, servicerouter}
have the capability to holistically address these challenges. As a result, they suffer from split-brain issues and suboptimal outcomes, since different systems manage different aspects independently.

\item \textbf{Validation}: 
While global service placement has been studied in the literature, prior production validations have been limited to special-purpose systems such as ML training~\cite{choudhury_mast_2024} or offline analytics~\cite{yugong}. Until now, there has been no evidence that a general-purpose solution is feasible given the diverse requirements of workloads. GSP is the first such solution validated at hyperscale, encompassing diverse services—from databases to ML inference—and managing heterogeneous resources including CPUs, GPUs, storage, and network.
\end{itemize}
\section{Background} \label{SEC:BACKGROUND}

\forspace{This section provides the necessary background to set the stage for later discussions.}

\paragraph{Terminology.}
Our private cloud comprises tens of \emph{regions}, each containing several datacenter buildings located within a few miles of one another, with each building referred to as a \emph{datacenter}.
We use the term \emph{service} broadly, whereas \emph{tenant} and \emph{domain} have specific meanings. In \cref{fig:placement}, each ML model is a \emph{tenant}. More generally, a tenant is an entity that can be independently replicated and deployed by \sys.
Multiple tenants can form a \emph{domain} and share a pool of servers.

\paragraph{Service examples.} 
\cref{tab:Workloads} summarizes representative services managed by GSP. Each multi-tenant service hosts many independently deployable tenants. For example, \IPNext, an ML inference service, operates O(100,000) GPUs to host O(10,000) ML models, each treated as an independent tenant. These models are deployed across 22 regions, with GSP re-optimizing deployment plans every 5 minutes to 1 hour. MySQL is a database platform built on the open-source MySQL, with each database deployed independently by GSP. \Laser is a key-value serving service that serves O(10,000) key-value tables; each table is independently deployable and can be sharded across multiple servers. Similarly, \Galileo builds indices for our social graph; each index is independently deployable and can be sharded. All of these are complex, hyperscale, stateful services.

\begin{table}[t!]
\centering
\resizebox{0.95\columnwidth}{!}{%
\begin{tabular}{|c|c|c|c|c|c|c|}
\hline
\textbf{Domain} &
  \textbf{Description} &
  \textbf{Tenants} &
  \textbf{\begin{tabular}[c]{@{}c@{}}Hardware \\ capacity\end{tabular}} &
  \textbf{\begin{tabular}[c]{@{}c@{}}Deployment\\ regions\end{tabular}} &
  \textbf{\begin{tabular}[c]{@{}c@{}}Deployment \\ review interval\end{tabular}} \\ \hline
\IPNext &
  \begin{tabular}[c]{@{}c@{}}ML inference\\ platform\end{tabular} &
  \begin{tabular}[c]{@{}c@{}}O(10,000) \\ ML models\end{tabular} &
  \begin{tabular}[c]{@{}c@{}}O(100,000) \\ GPUs\end{tabular} &
   22 & \begin{tabular}[c]{@{}c@{}}5 minutes \\ to 1 hour\end{tabular}
   \\ \hline
MySQL &
  \begin{tabular}[c]{@{}c@{}}Database\\ platform\end{tabular} &
  \begin{tabular}[c]{@{}c@{}}O(100,000) \\ databases\end{tabular} &
  \begin{tabular}[c]{@{}c@{}}O(100,000)\\ servers\end{tabular} &
   9 & 24 hours   
   \\ \hline
\Laser &
  \begin{tabular}[c]{@{}c@{}}Key-value\\ store platform\end{tabular} &
  \begin{tabular}[c]{@{}c@{}}O(10,000) \\ tables\end{tabular} &
  \begin{tabular}[c]{@{}c@{}}O(100,000) \\ servers\end{tabular} &
   18 & 5 hours  
   \\ \hline
\Galileo &
  \begin{tabular}[c]{@{}c@{}}Graph index\\ platform\end{tabular} &
  \begin{tabular}[c]{@{}c@{}}O(1,000)\\ indices\end{tabular} &
  \begin{tabular}[c]{@{}c@{}}O(10,000) \\ servers\end{tabular} &
  18 & 12 hours
   \\ \hline
\end{tabular}%
}
\caption{Representative services managed by GSP.}
\label{tab:Workloads}
\vspace{-1.5em}
\end{table}

\begin{figure}[b!]
    \centering \includegraphics[keepaspectratio,width=\figshrink\columnwidth]{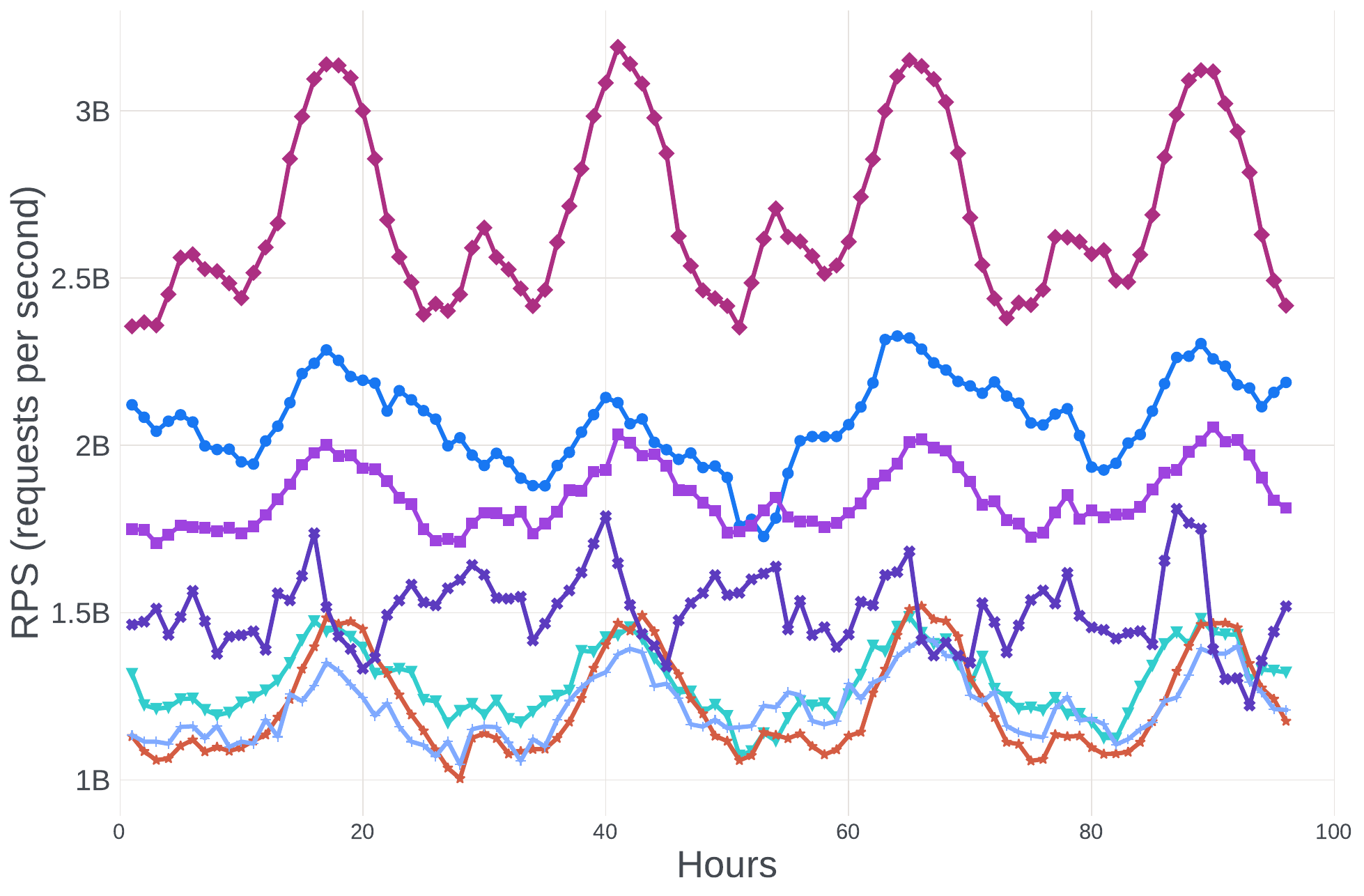}
    \caption{Request-rate changes. Each line represents a service.} 
    \label{fig:GlobalDemandShift}
\end{figure}

\ignore{
\begin{figure}[] 
    \centering \includegraphics[keepaspectratio,width=\figshrink\columnwidth]{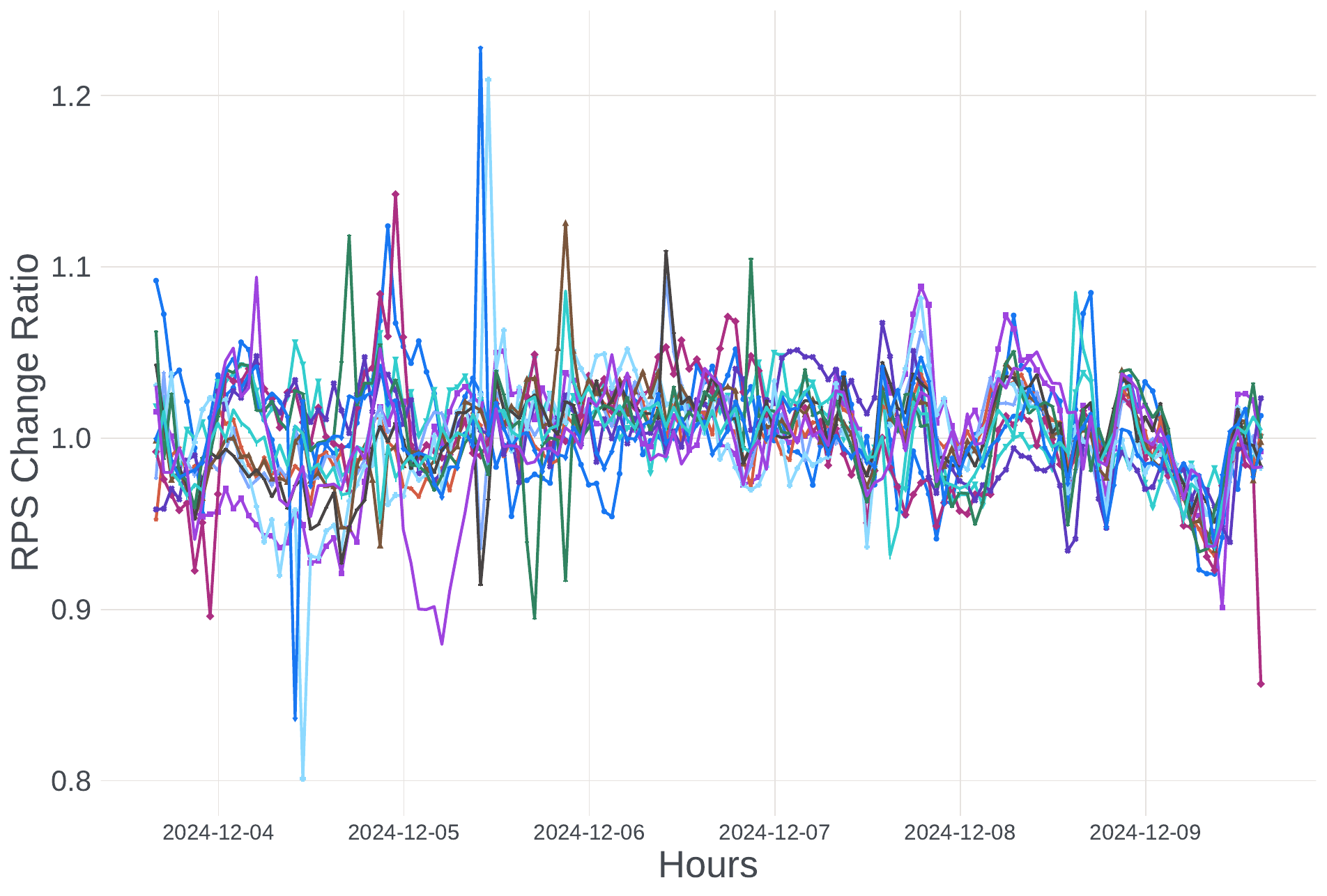}
    \caption{Regional load changes. Each line represents a region.}
    \label{fig:RegionalDemandRatio}
\end{figure}
}

\paragraph{Changing workloads.}
\cref{fig:GlobalDemandShift} shows the request per second (RPS) for seven large services. The top line, with an average of $2.5$ billion RPS, is \Laser. While all services exhibit daily patterns, there is notable day-to-day variation. Therefore, \sys must continuously adjust service placements.

\begin{figure}
    \centering\includegraphics[keepaspectratio,width=\figshrink\columnwidth]{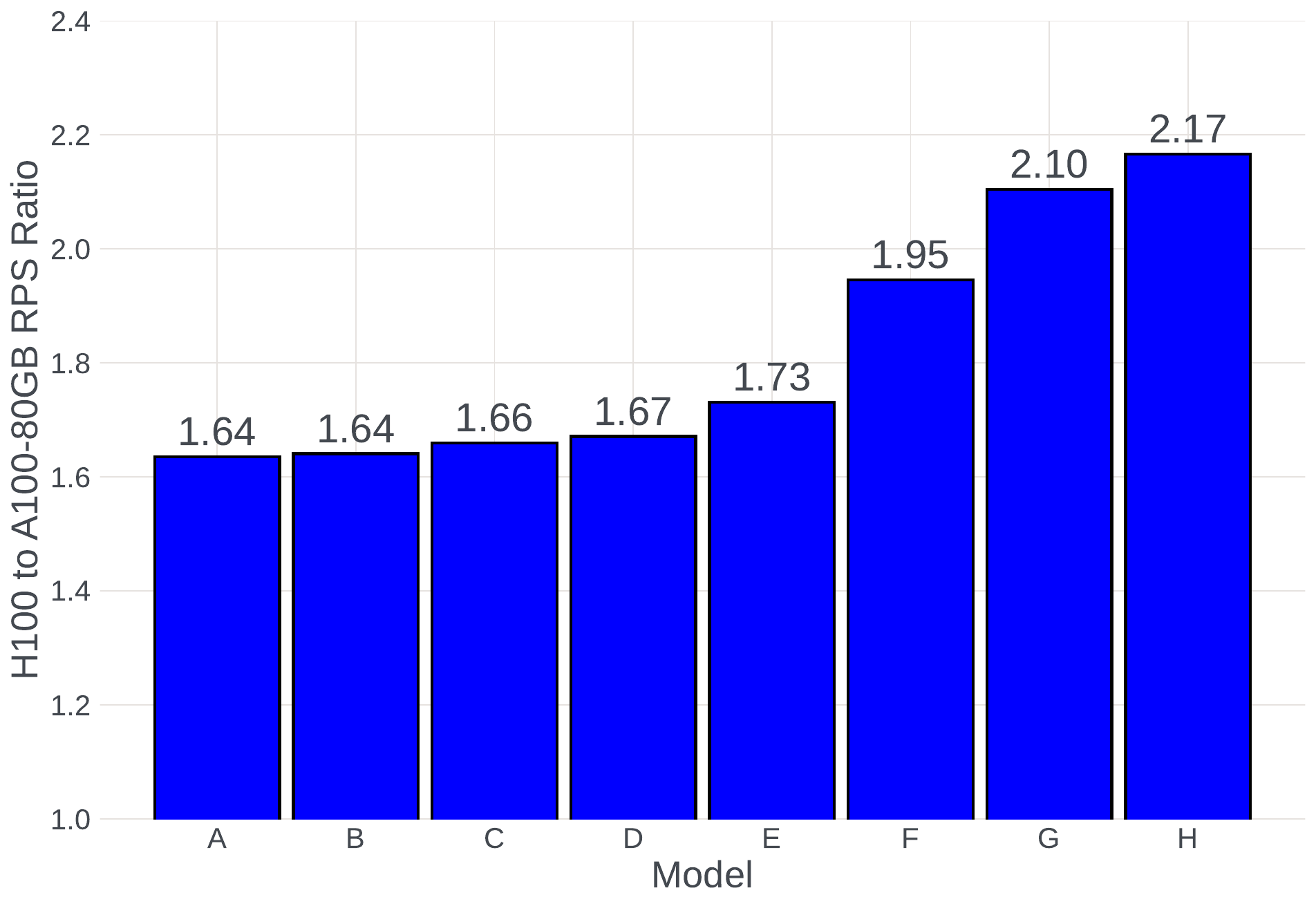}
    \caption{Relative throughput between H100 and A100 GPUs.}
    \label{fig:IPNEXTQPS1}
\end{figure}

\paragraph{Heterogeneous hardware.} \label{SS:Background:HH}
\IPNext uses various accelerators for ML inference, including \NVD's A100 and H100, AMD's MI300X, and our in-house custom AI ASIC.
\cref{fig:IPNEXTQPS1} shows the relative throughput between H100 and A100 for eight production models. While H100 consistently outperforms A100, the exact ratio varies widely, from 1.64 to 2.17. 
Therefore, GSP should allocate GPUs to models that can most efficiently utilize them.

\ignore{
\begin{figure}
    \centering \includegraphics[trim={0pt 120pt 0pt 120pt},clip, keepaspectratio,width=\columnwidth]{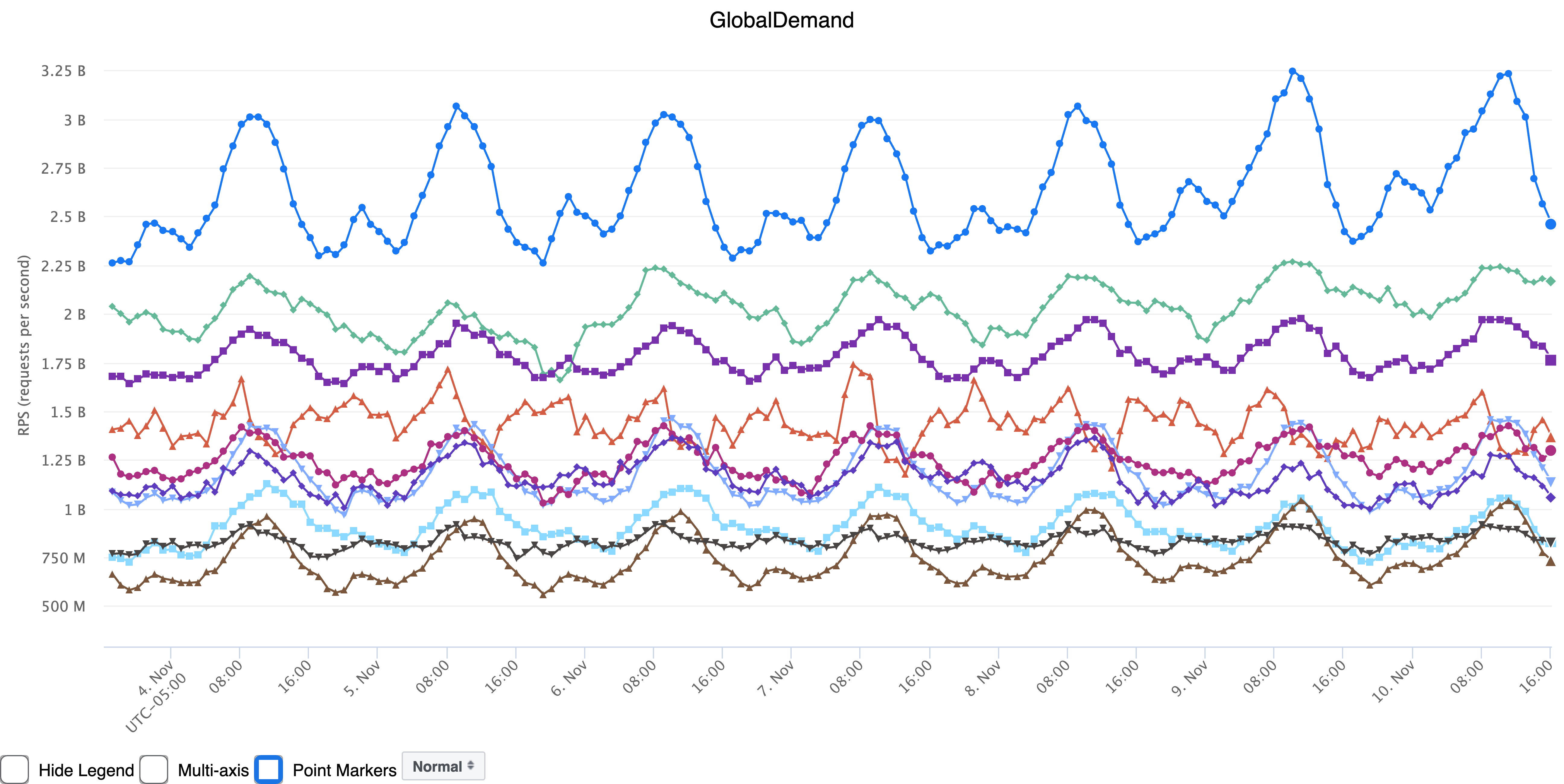}
    \caption{Changes in request rate, with each line representing a large service.}
    \label{fig:GlobalDemandShift}
\end{figure}}

\ignore{
\begin{figure*}[]
\begin{subfigure}{.31\textwidth}
    \centering
    \includegraphics[keepaspectratio,width=\figshrink\columnwidth]{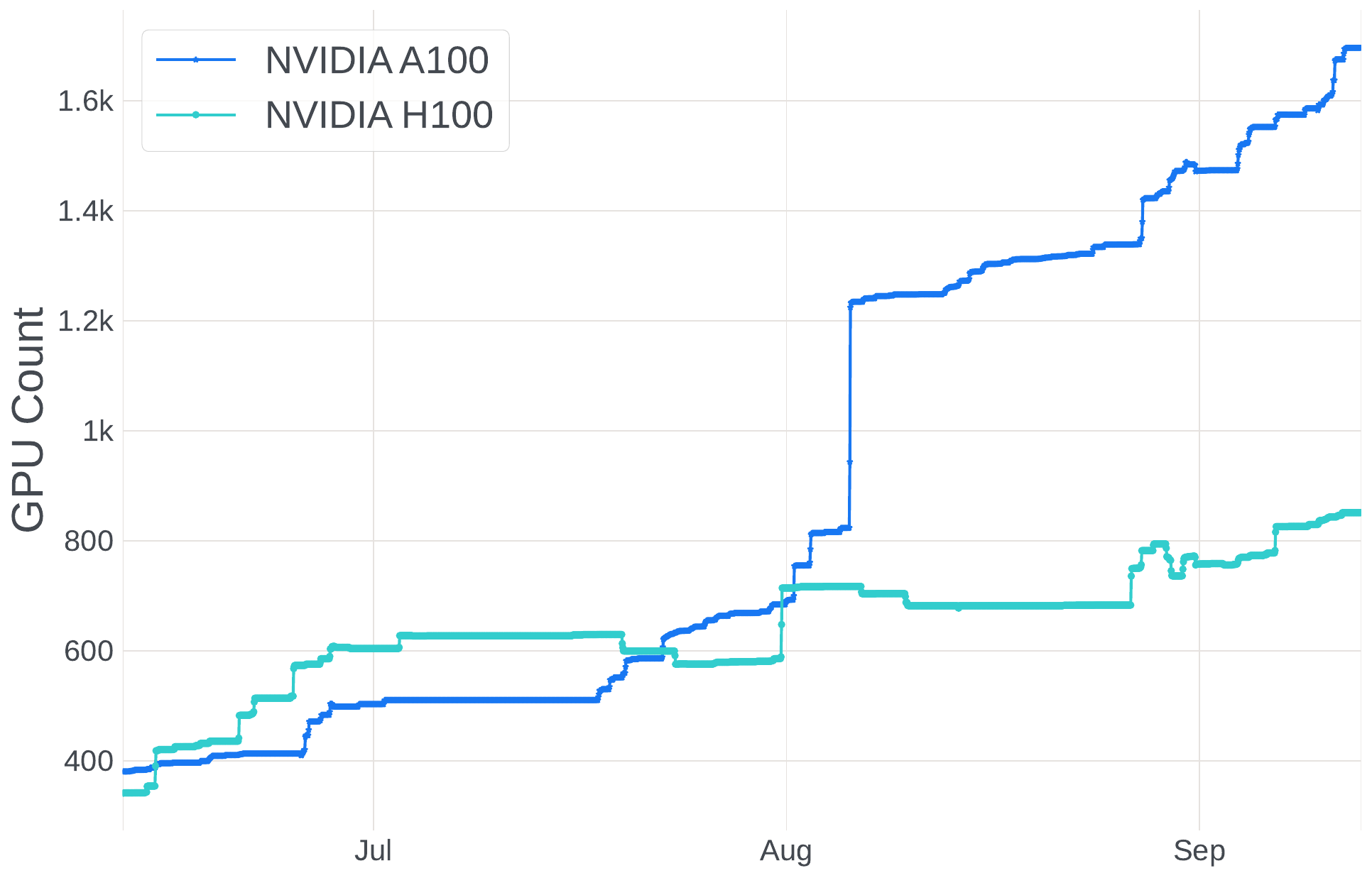}
    \caption{One team's global capacity by GPU types.} 
    \label{fig:GPUCapacityVendor}
\end{subfigure}
\hspace{1em}
\begin{subfigure}{.31\textwidth}
  \centering
    \includegraphics[keepaspectratio,width=\figshrink\linewidth]{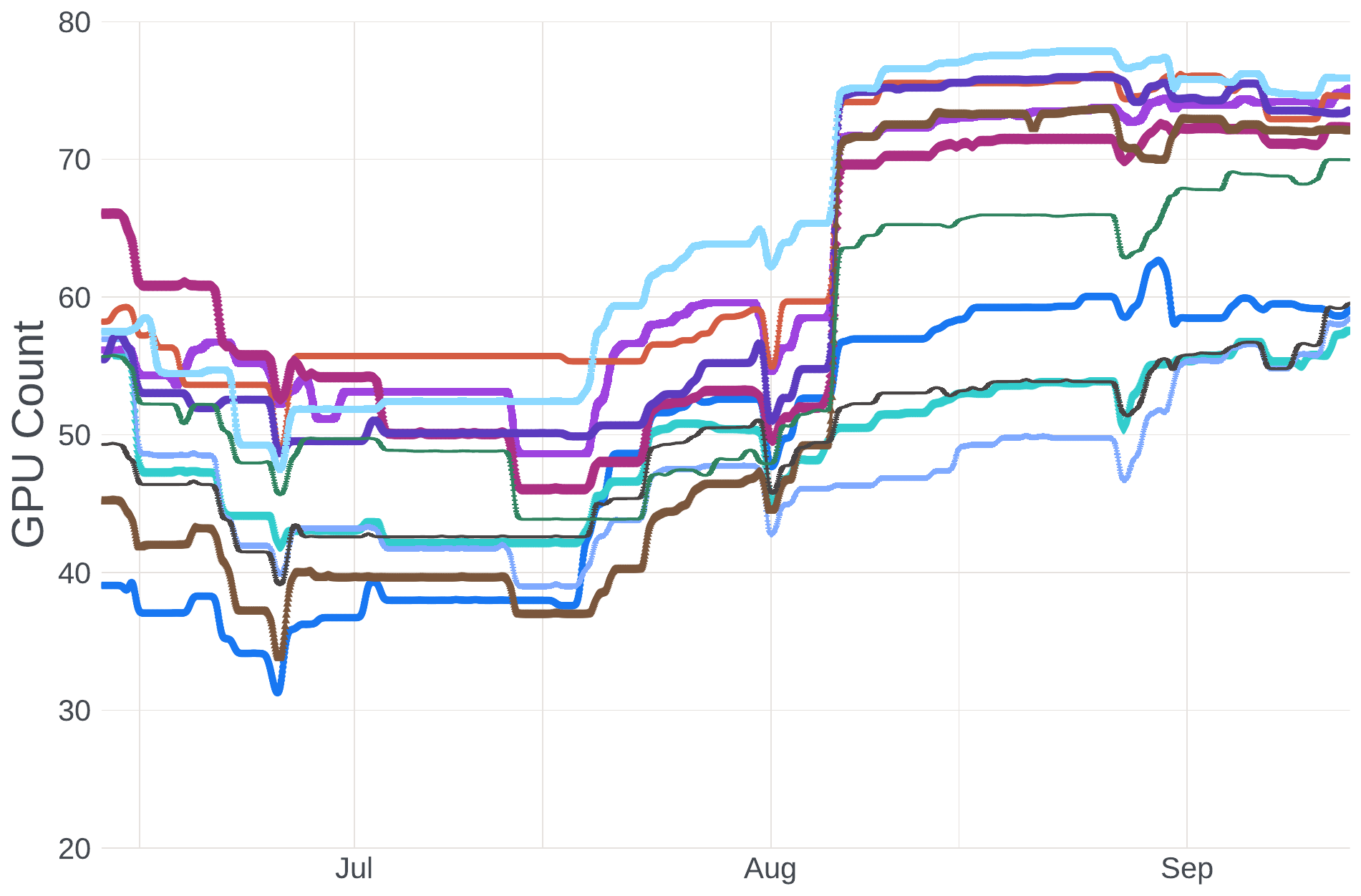}
    \caption{Regional capacity for A100.} 
    \label{fig:GPUCapacityVendorA100}
\end{subfigure}%
\hspace{1em}
\begin{subfigure}{.31\textwidth}
  \centering
    \includegraphics[keepaspectratio,width=\figshrink\linewidth]{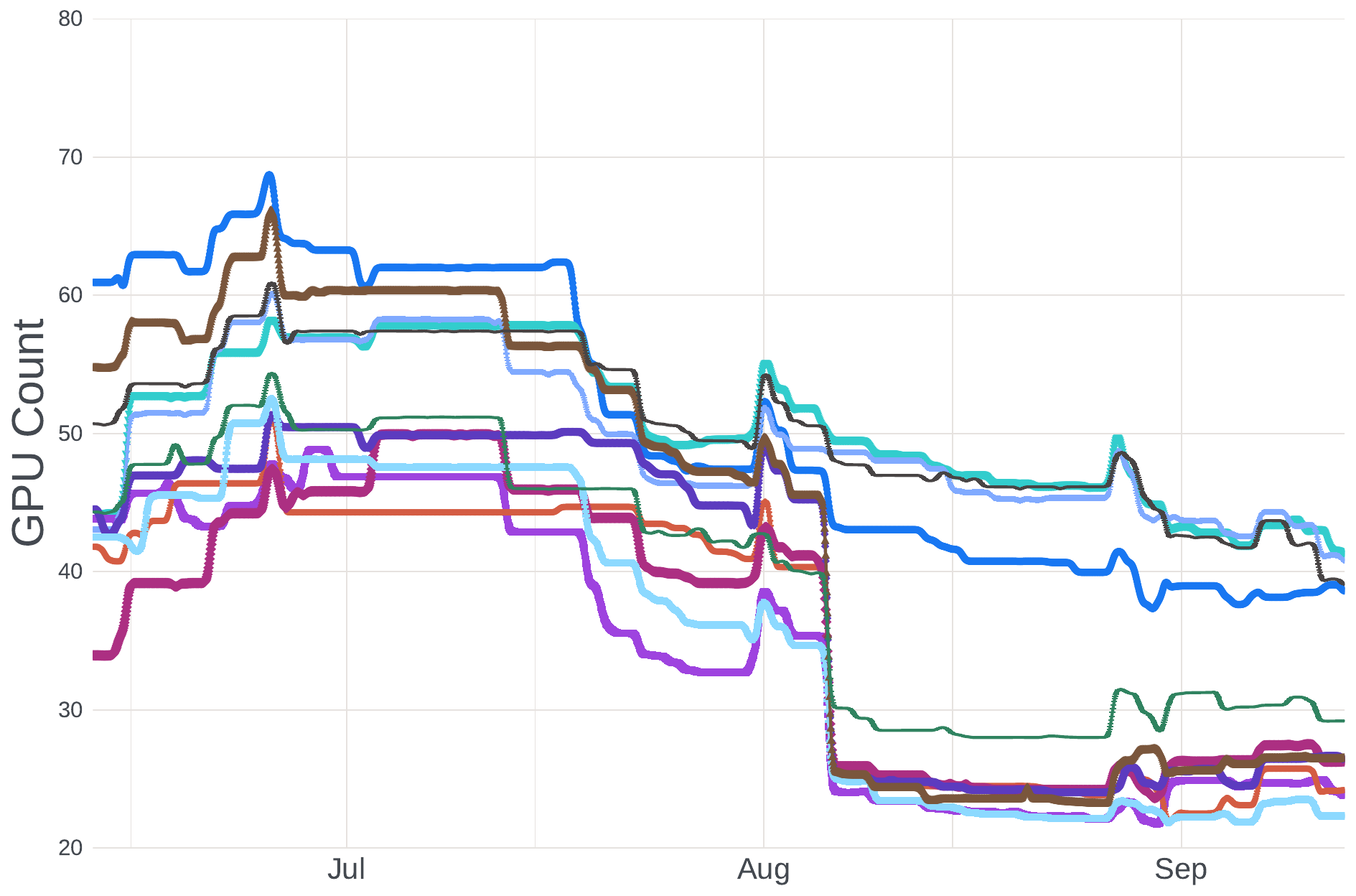}
    \caption{Regional capacity for H100.} 
    \label{fig:GPUCapacityVendorH100}
\end{subfigure}
\caption{Fluctuations in GPU supply for a single team. In figures (b) and (c), each line represents a region.}
\label{fig:GPUCapacity}
\vspace{-1em}
\end{figure*}
}

\begin{figure}[]
\begin{subfigure}{.48\columnwidth}
  \centering
    \includegraphics[width=\hsize]{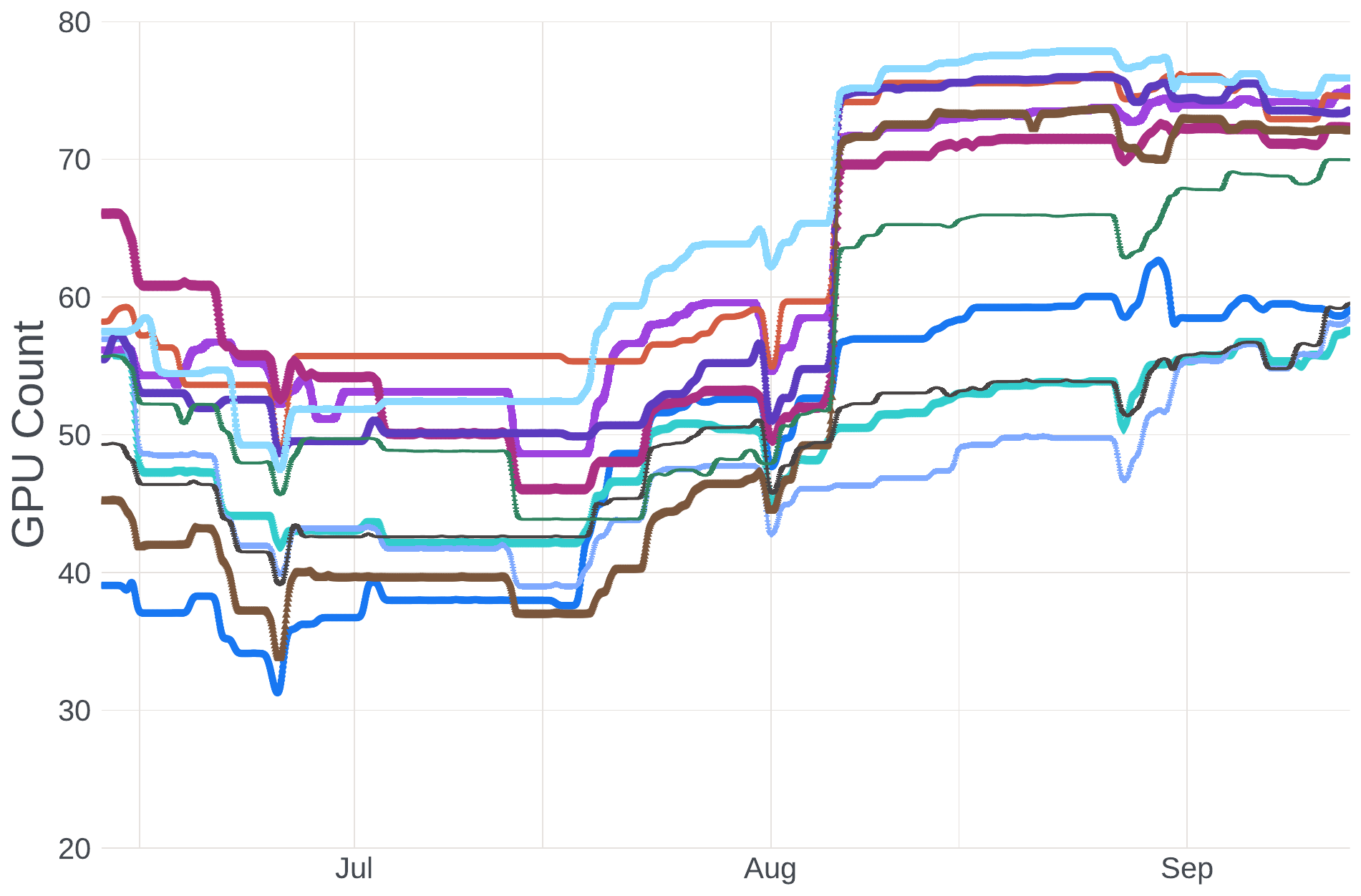}
    \caption{Regional capacity for A100.} 
    \label{fig:GPUCapacityVendorA100}
\end{subfigure}%
\begin{subfigure}{.48\columnwidth}
  \centering
    \includegraphics[width=\hsize]{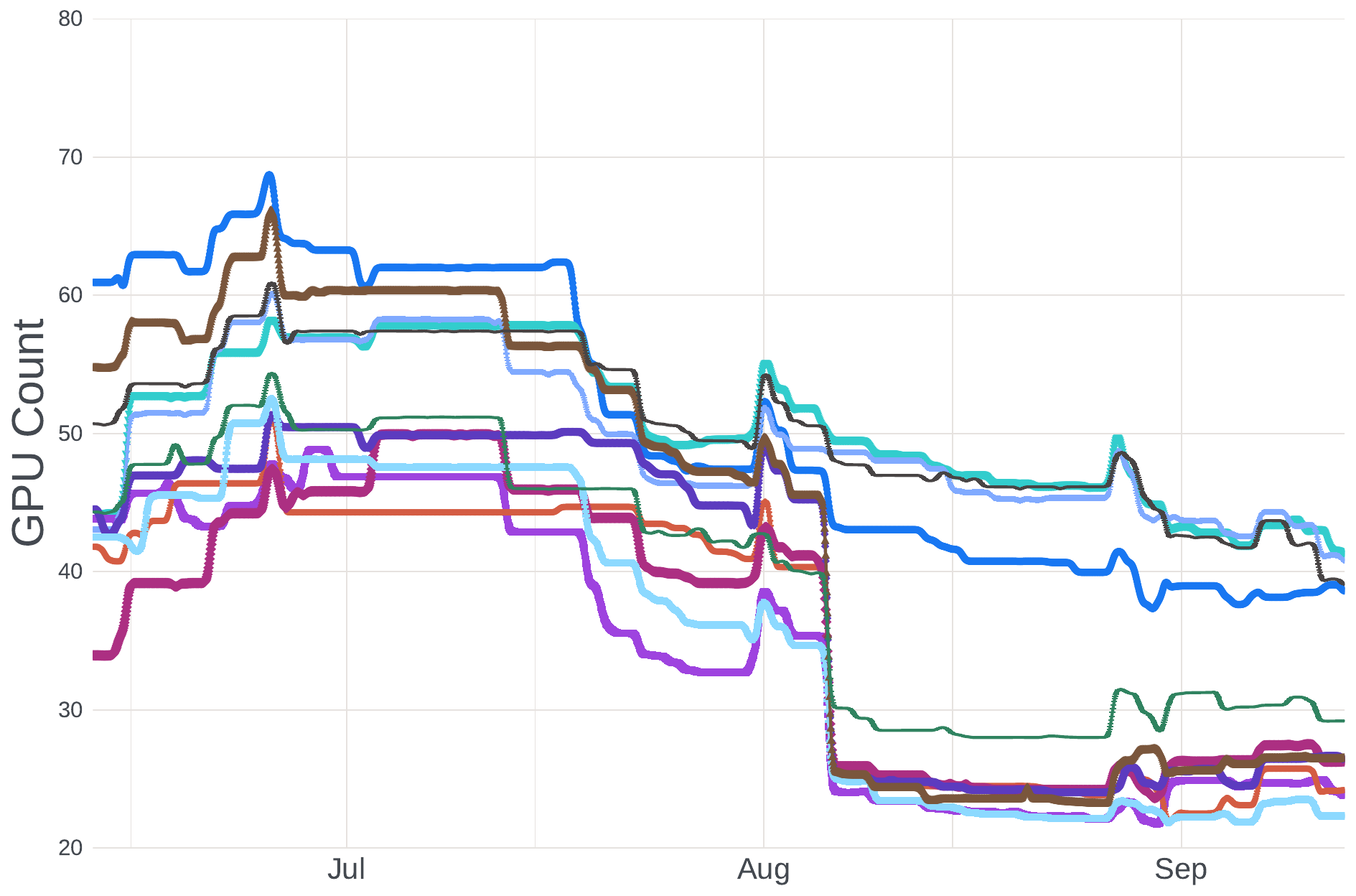}
    \caption{Regional capacity for H100.} 
    \label{fig:GPUCapacityVendorH100}
\end{subfigure}
\caption{Fluctuations in GPU supply for a single team. Each line represents a region.}
\label{fig:GPUCapacity}
\end{figure}

\ignore{
\begin{figure}
\centering
\includegraphics[keepaspectratio,width=.9\linewidth]{Figures/GPUS_Capacity.png}
\caption{GPUs assigned to a set of models broken down by GPU kind}
\label{fig:GPUHWCapacityShift}
\end{figure}
}

\paragraph{Changing hardware supplies.} \label{SS:Background:ChangingHWSupply}
In our cloud, the Capacity Planner (similar to~\cite{flux}) and the Machine Allocator (similar to~\cite{ras}) work together to allocate GPU capacity to teams.
\cref{fig:GPUCapacity}
 shows that the regional distribution of A100 and H100 capacities for a team fluctuates significantly.
These dynamics require GSP to continuously update ML model deployments.

\begin{figure}[b!]
\vspace{-1em}
    \centering
    \includegraphics[keepaspectratio,width=\figshrink\columnwidth]{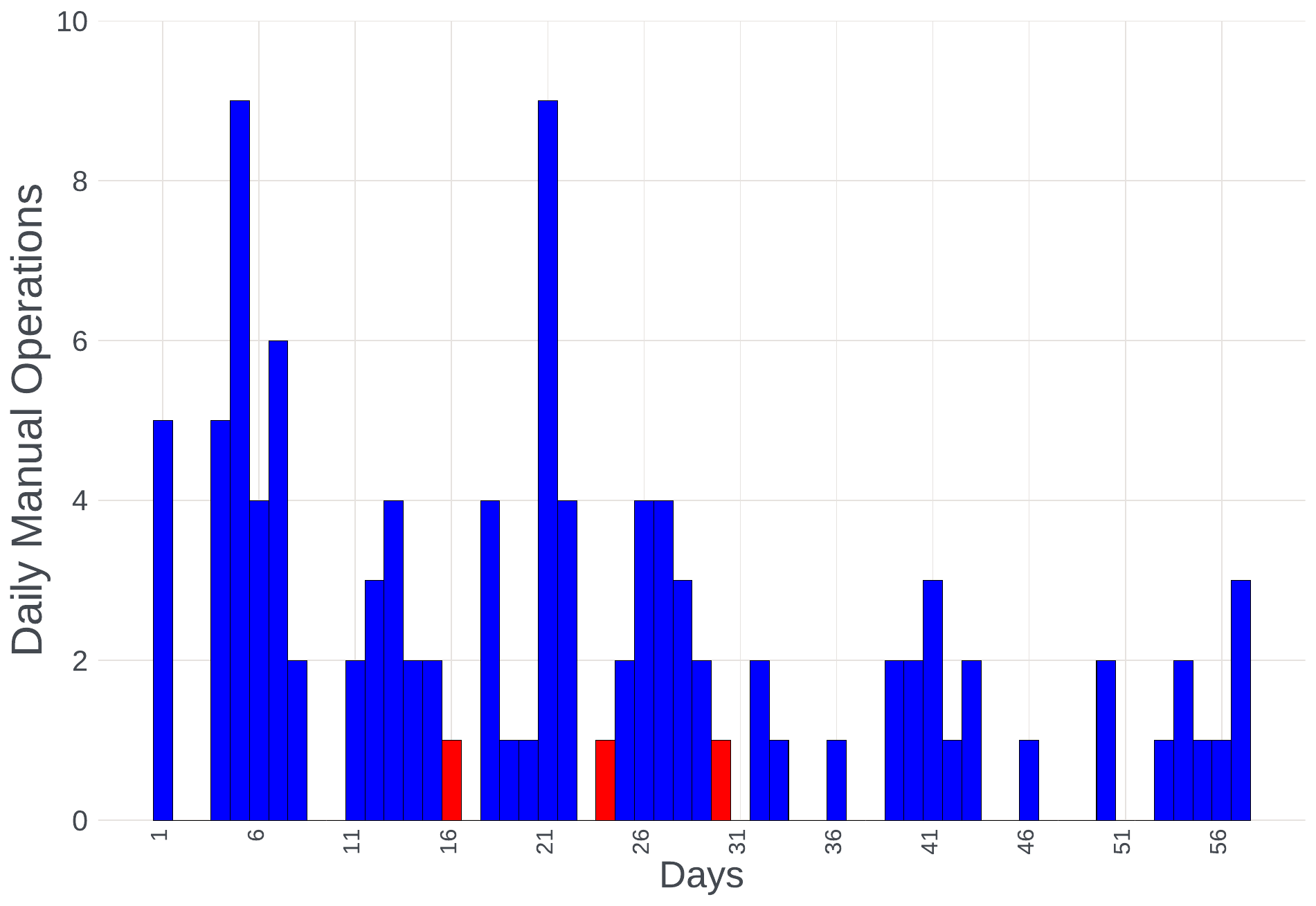}
    \caption{Manual operations for region assignment. Blue and red bars represent weekdays and weekends, respectively.}
    \label{fig:ManualEffortSM}
\end{figure}

\paragraph{Manual optimization of service placement.}
\Metas stateful-service controller (similar to~\cite{slicer,shardmanager}) provides a \emph{mechanism} for migrating tenants across regions. However, it requires service owners to manually define the \emph{policy} that specifies the assignment of each tenant to specific regions. As workloads and hardware resources evolve, these policies must be continually updated. \Cref{fig:ManualEffortSM} shows the daily number of such manual policy changes for a Paxos-based database. On average, 1.85 changes occurred per day, with a peak of 9 changes on certain days. 
To reduce the toil of manual policy updates, we are in the process onboarding the database onto GSP.

\ignore{
CQ: I commented out the following because the SLO data appear to be too coarse-grained to show good insights.

\paragraph{Latency SLO} \label{SS:LatencyDemands}

Table~\ref{tab:latency} shows the 99th-percentile (P99) latency SLO distribution of tenants managed by GSP. 24.24\% of tenants with a latency requirement of 1 ms must be placed in the same region as their clients. 42.85\% of tenants with a 50 ms latency requirement can tolerate most cross-region latency within North America. 29.92\% of tenants do not specify a latency SLO, allowing them to be placed in any region globally. The remaining 2.99\% of tenants have varying latency SLOs. These data highlight two key points: First, tenants have different latency SLOs, which require GSP to manage them accordingly. Second, prior to GSP, operators could not manually handle fine-grained latency SLOs, resulting in the use of coarse-grained latency SLOs, with most tenants using either 1 ms or 50 ms SLOs. As GSP adoption matures and its automation capabilities for fine-grained latency management are fully utilized, we expect tenants to adopt more diversified and fine-grained latency SLOs.

\setlength{\tabcolsep}{2pt}  

\begin{table}[h!]
\centering
\resizebox{\columnwidth}{!}{%
\begin{tabular}{|c|c|c|c|c|c|c|c|c|c|}
\hline
SLO & 1 ms             & 30 ms  & 40 ms  & 50 ms            & 70 ms  & 80 ms  & 100 ms & 200 ms & None             \\ \hline
Percentage  & \textbf{24.24\%} & 2.65\% & 0.05\% & \textbf{42.85\%} & 0.05\% & 0.02\% & 0.02\% & 0.17\% & \textbf{29.92\%} \\ \hline
\end{tabular}%
}
\caption{P99 latency SLO of tenants managed by GSP.}
\label{tab:latency}
\end{table}

\ignore{
\begin{table}[]
\resizebox{\columnwidth}{!}{%
\begin{tabular}{|l||r|r|r|}
\hline
Latency SLO         & \multicolumn{1}{l|}{All Tenants} & \multicolumn{1}{l|}{Laser-Only} & \multicolumn{1}{l|}{Laser Size-Weighted} \\ \hline
1ms   & \textbf{24.24\%} & \textbf{20.32\%} & \textbf{20.50\%} \\ \hline
30ms  & 2.65\%           & 3.46\%           & \textbf{8.63\%}  \\ \hline
40ms  & 0.05\%           & 0.00\%           & 0.00\%           \\ \hline
50ms  & \textbf{42.85\%} & \textbf{62.64\%} & \textbf{56.91\%} \\ \hline
70ms  & 0.05\%           & 0.00\%           & 0.00\%           \\ \hline
80ms  & 0.02\%           & 0.00\%           & 0.00\%           \\ \hline
100ms & 0.02\%           & 0.02\%           & \textbf{9.15\%}  \\ \hline
200ms & 0.17\%           & 0.13\%           & 0.80\%           \\ \hline
Latency-Insensitive & \textbf{29.92\%}                 & \textbf{13.43\%}                & \textbf{4.00\%}                          \\ \hline
\end{tabular}%
}
\caption{Distribution of latency SLO values for (left to right): all tenants, Laser's tenants, and Laser's tenants weighted using their siz.}
\label{tab:my-table}
\end{table}
}
}

\ignore{

\begin{figure}
    \centering
    \includegraphics[trim={0pt 50pt 0pt 50pt}, clip, keepaspectratio,width=0.7\columnwidth,]{Figures/used_latencies.png}
    \caption{Distribution of latency SLO values for tenants at \meta.}
    \label{fig:LatencyPie}
\end{figure}}

\ignore{
\cref{fig:LatencyPie} shows the breakdown of tenants to latency SLO values. The majority of tenants aligned to a middle-of-the-road value of $50$ms. The other two major groups are
$1$ms and \TODO{no-demand}. Tenants that set required latency to 1ms (the lowest legal value) provide time-sensitive output and thus require a replica (or multiple) inside the region to serve requests. Tenants that do not set a latency requirement at all enable \sys to place them on less-desired regions, which in turn enable \sys to prioritize latency-intensive services. Other latency SLO values range from $30$ to $200$ms.

\ignore{
\begin{figure}
    \centering
    \includegraphics[keepaspectratio,width=\columnwidth]{Figures/weighted_latencies.png}
    \caption{Latency SLO values for all tenants in one storage-intensive service at \meta. The left pie-chart shows counts, while the right one provides a weighted tenant's storage size.}
    \label{fig:LatencyPieStorageWeighted}
\end{figure}}

\cref{fig:LatencyPieStorageWeighted} shows another view of latency SLO values, this time focused on one storage-intensive service at \meta. The left pie-chart shows un-weighted counts for tenants latency SLO values, same as \cref{fig:LatencyPie}, whereas the right pie-chart  contains a (tenant-storage-)size-weighted version. Examining the two pie-charts uncovers that that bigger tenants would more likely have a latency SLO.
}

\section{Design Space Exploration}
\label{section:explore}

The grand vision of a planet-scale computer opens up a vast design space. This section examines alternative designs through the lens of lessons learned from our experience.

\begin{figure}[b!]
\centering
\includegraphics[width=\hsize]{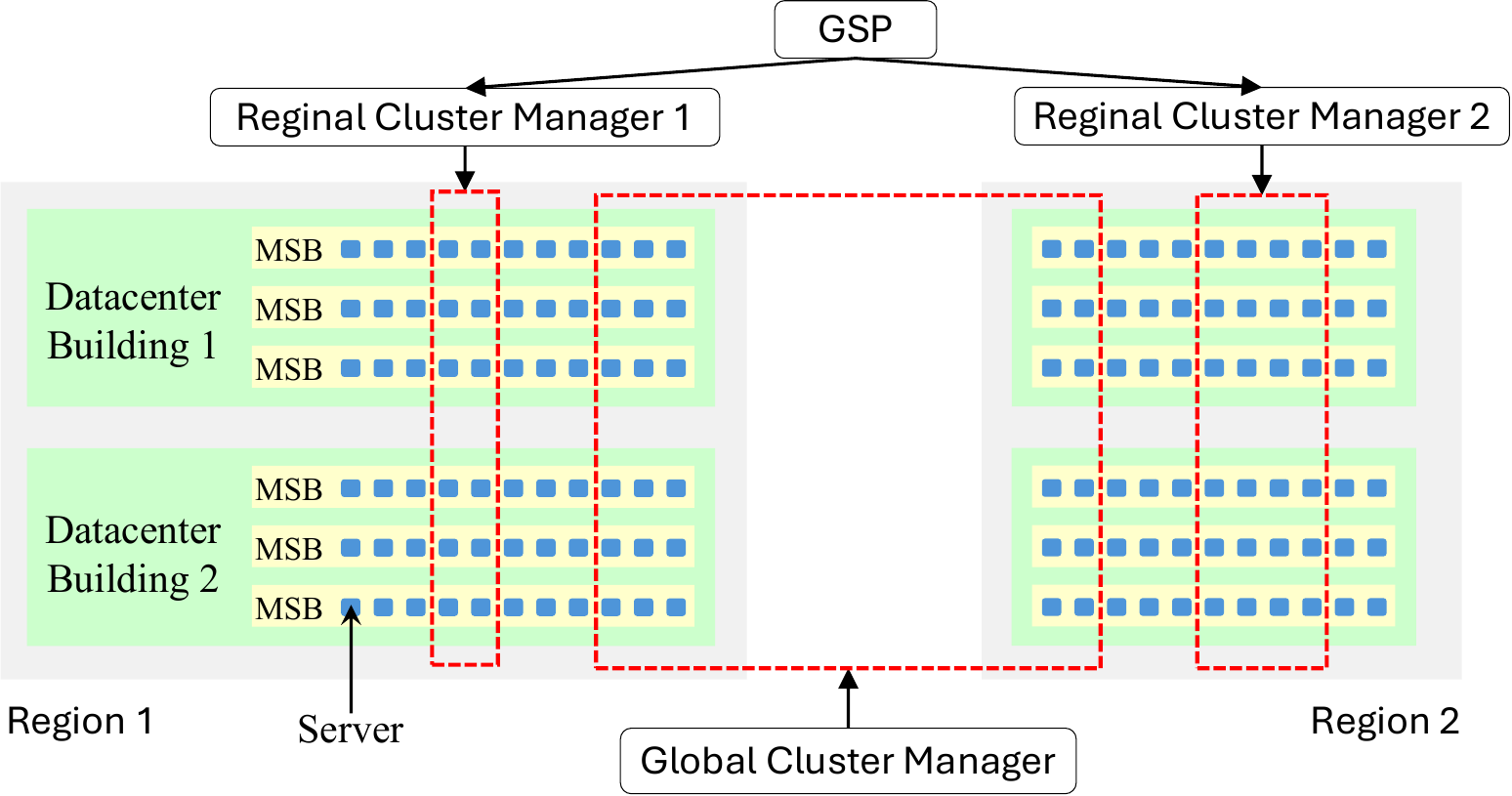}
\caption{The federated-region approach (GSP) versus the region-oblivious approach (i.e., Global Cluster Manager).}
\label{fig:virtual-cluster}
\end{figure}

\subsection{Degree of Region Awareness}

A key dimension for partitioning the design space is the extent to which region boundaries are abstracted from users. Along this dimension, we identify three approaches.

\paragraph{Isolated-region approach.} This approach requires users to manually partition services into regional deployments. This remains the default in public clouds and is still used by most services at \meta due to legacy reasons. While users choose which regions host a service, each region can independently autoscale a service based on local demand. However, a key limitation is that regional autoscaling is reactive and operates in isolation. For instance, if one region needs to scale up due to increased traffic but lacks hardware capacity, autoscaling fails to respond. In contrast, GSP can scale up in another region and shift traffic accordingly.

\paragraph{Region-oblivious approach.} To set the stage, we first describe the datacenter topology. \cref{fig:virtual-cluster} shows two regions, each comprising two datacenters. Each datacenter contains three Main Switch Boards (MSBs), which handle power distribution and also serve as sub-datacenter fault domains, with other infrastructure components (e.g., networking) aligned with the MSB boundary. Typically, a physical cluster or availability zone in the cloud aligns with a physical datacenter topology and is managed by a dedicated cluster manager. For example, a physical cluster may comprise all servers within an MSB or an entire datacenter. 

We have evolved our cluster manager from managing physical clusters to managing virtual clusters. In \cref{fig:virtual-cluster}, the virtual cluster managed by Regional Cluster Manager 1 consists of 12 servers spread across 6 MSBs and 2 datacenters. This wide distribution improves fault tolerance. For instance, if an MSB fails, the virtual cluster only loses 2 servers, and the impacted containers can be restarted on healthy servers in the virtual cluster. In contrast, if a cluster manager manages a physical cluster comprising all servers in an MSB, the failure of that MSB results in no healthy servers remaining in the cluster.

We now present the \emph{region-oblivious approach} implemented by the Global Cluster Manager (GCM) in \cref{fig:virtual-cluster}. Its global virtual cluster comprises servers from different regions. The GCM treats these servers as interchangeable, placing containers on them without regard to region. While this simplicity enables cross-region container migration in response to whole-region failures, it is unsuitable for latency-sensitive services due to the lack of regional awareness in placement and the resulting high cross-region latency.

\paragraph{Federated-region approach.} 
GSP adopts this approach, acting as a federation manager that coordinates multiple Regional Cluster Managers and automates the partitioning of a service across regions, as depicted in \cref{fig:virtual-cluster}. 

GSP is designed to address the limitations of the other two approaches. All three approaches are actively used in our cloud, and we compare them in \cref{tab:federated-approach}. 

\begin{table}[b]
\centering
\resizebox{\columnwidth}{!}{%
\begin{tabular}{|c|c|c|l|}
\hline
\textbf{Approach} &
  \textbf{\begin{tabular}[c]{@{}c@{}}Managed\\ servers\end{tabular}} &
  \textbf{\begin{tabular}[c]{@{}c@{}}Time\\ in use\end{tabular}} &
  \multicolumn{1}{c|}{\textbf{Targeted services}} \\ \hline
\begin{tabular}[c]{@{}c@{}}Isolated-region \\ approach\end{tabular} &
  O($10^6$) &
  \textgreater 10 years &
  \begin{tabular}[c]{@{}l@{}}This approach remains dominant due to legacy reasons \\ and requires many manual operations from users.\end{tabular} \\ \hline
\begin{tabular}[c]{@{}c@{}}Region-oblivious\\ approach (GCM)\end{tabular} &
  O($10^6$) &
  $\sim$10 years &
  \begin{tabular}[c]{@{}l@{}}Supports 28\% of all services, primarily latency-tolerant, \\ smaller services. A surprising fact is the sheer number \\ of these services and the widespread adoption of GCM, \\ driven by the toil of using the isolated-region approach. \end{tabular} \\ \hline
  \begin{tabular}[c]{@{}c@{}}Federated-region\\ approach (GSP)\end{tabular} &
  O($10^5$) &
  3 years &
  \begin{tabular}[c]{@{}l@{}}Supports latency-sensitive services with complex \\ requirements, such as SQL databases and GPU inference. \end{tabular} \\ \hline
\end{tabular}%
}
\caption{Comparing the approaches adopted in our cloud.}
\label{tab:federated-approach}
\end{table}
\label{ss:functions}

\subsection{Design Goals}

The design goals for GSP include automating region selection during service placement, optimizing global RPC latency, balancing load across regions, selecting optimal hardware for services, and preparing for whole-region failures. We use these goals to compare GSP with other federation approaches in \cref{tab:fed}. Although these goals may initially appear disparate—risking an overly complex, ad hoc solution—we will show that \sys can systematically address them within a unified framework by fomulating them as a single constrained optimization problem.

\renewcommand{\arraystretch}{1}
\setlength{\tabcolsep}{2pt}
\begin{table}[h]
\centering
\resizebox{\columnwidth}{!}{%
\begin{tabular}{|c|c|c|c|c|c|c|c|c|}
\hline
 &
  GSP &
  Volley\cite{agarwal_volley_2010} &
  \cite{rossi_geo-distributed_2020,rossi_elastic_2019} &
  mck8\cite{tamiru_mck8s_2021} &
  MAST\cite{choudhury_mast_2024} &
  Yugong\cite{yugong} &
  Hydra\cite{hydra} &
  KubFed\cite{k8s-federation} \\ \hline
\begin{tabular}[c]{@{}c@{}}Workloads \\ (batch or online)\end{tabular}                    & Online & Online & Online & Online & Batch & Batch & Batch & Both \\ \hline
\begin{tabular}[c]{@{}c@{}}Region\\ selection\end{tabular}                                & {\color{blue}\checkmark}      & {\color{blue}\checkmark}      & {\color{blue}\checkmark}      & {\color{blue}\checkmark}      & {\color{blue}\checkmark}     & {\color{blue}\checkmark}     & {\color{red}X}     & {\color{red}X}    \\ \hline
\begin{tabular}[c]{@{}c@{}}Optimize global \\ RPC latency \end{tabular} & {\color{blue}\checkmark}      & {\color{blue}\checkmark}      & {\color{blue}\checkmark} & {\color{blue}\checkmark}            & {\color{red}X}     & {\color{red}X}     & {\color{red}X}     & {\color{red}X}    \\ \hline
\begin{tabular}[c]{@{}c@{}}Optimize global \\ load balancing\end{tabular} & {\color{blue}\checkmark}      & {\color{red}X}      & {\color{red}X} & {\color{red}X}            & {\color{red}X}     & {\color{red}X}     & {\color{red}X}     & {\color{red}X}    \\ \hline
\begin{tabular}[c]{@{}c@{}}Hardware\\ selection\end{tabular}                              & {\color{blue}\checkmark}      & {\color{red}X}      & {\color{red}X}      & {\color{red}X}      & {\color{blue}\checkmark}     & {\color{red}X}     & {\color{red}X}     & {\color{red}X}    \\ \hline
\begin{tabular}[c]{@{}c@{}}Disaster\\ preparation \end{tabular}                           & {\color{blue}\checkmark}      & {\color{red}X}      & {\color{red}X}      & {\color{red}X}      & {\color{red}X}     & {\color{red}X}     & {\color{red}X}     & {\color{red}X}    \\ \hline
\end{tabular}%
}
\caption{Comparison of different federation solutions.}
\label{tab:fed}
\end{table}
\renewcommand{\arraystretch}{1.0}
\setlength{\tabcolsep}{6pt}

GSP's design goals are informed by our production experience. The GSP project was initially launched as a general-purpose replacement for KVStore's custom tool for placing key-value tables across regions. Since KVStore clients are highly latency-sensitive—with SLOs ranging from 1 ms to 50 ms—latency-aware service placement is a core requirement for GSP. Additionally, through production experience, we found that our cloud's service mesh sometimes made routing decisions that were not well aligned with GSP’s service placement, resulting in high latencies or RPC errors. To address this, we enhanced GSP to output routing tables aligned with service placement and use them to guide the service mesh's routing decisions.

Disaster preparation is a key requirement for GSP, as our cloud's fault-tolerance contract mandates that services withstand the simultaneous loss of an entire region, one MSB per region (where an MSB is a sub-datacenter fault domain), and a certain percentage of randomly failing servers. To ensure compliance, our cloud regularly conducts large-scale fire drills involving region and MSB failures, with the expectation that services continue to operate normally. GSP is designed to handle preparation for whole-region failures, while cluster managers address MSB and individual server failures locally, since these do not require cross-region planning.

After successfully supporting \mbox{KVStore}, we expanded GSP to other services. The process was smooth until we encountered MLInfer, which uses GPUs. Unlike CPUs, different GPU types (A100, H100, MI300X, and our in-house AI ASIC) are highly heterogeneous, and the performance of ML models can vary significantly across them (\cref{fig:IPNEXTQPS1}). To address this, we extended GSP with the capability for fine-grained hardware selection during service placement.

While GSP adoption is growing rapidly, we do not plan to use GSP for the global placement of GPU-based ML training, as our cloud already has a mature ML scheduler (similar to~\cite{choudhury_mast_2024}). Moreover, ML training has unique requirements not shared with other services—such as orchestrating bulk data transfers to ensure co-location of training data and GPUs.

\subsection{GSP's Compositional Approach}

There are two ways to building GSP: (1) a vertically integrated design that develops the federation manager and all dependencies from scratch (e.g., global routing, stateful service management), or (2) a compositional approach that reuses existing cloud-management tools, modifying them only when necessary. While the first approach may produce a more coherent and optimized system, its complexity makes success unlikely. Our previous platform-as-a-service projects struggled with adoption for this reason—introducing too many changes and new components at once, where a single suboptimal choice could undermine the entire platform.

Based on these lessons, GSP adopted a compositional approach. We divided the vision of a planet-scale computer into independent, orthogonal functions, each developed and deployed as standalone cloud-management systems over the past decade, delivering immediate value. After validating these components in production, we introduced GSP to unify them into a cohesive solution that realizes the original vision.

Concretely, GSP leverages RAS~\cite{ras} for assigning servers to virtual clusters, Twine~\cite{tang_twine_2020, borg} for cluster management, Shard Manager~\cite{shardmanager} for stateful service management, ServiceRouter~\cite{servicerouter} for global routing, ServiceLab~\cite{servicelab} and Kraken~\cite{veeraraghavan2016kraken} for measuring service throughput on specific hardware, and Flux~\cite{flux} for global capacity management. GSP formulates a constrained optimization problem to optimize global resource allocation and RPC routing. It leverages Rebalancer~\cite{rebalancer} to solve this problem and generate a deployment plan, then orchestrates other cloud-management systems to execute the plan.

\ignore{
\subsection{Summary of Novelty}
\label{ss:novelty}

Previous federation solutions~\cite{hydra,yugong,k8s-federation} primarily focus on finding resources across multiple clusters to host a job, while some~\cite{tamiru_mck8s_2021,rossi_elastic_2019,rossi_geo-distributed_2020} also optimize service latency.

In contrast, a distinguishing feature of GSP is its integration of disaster preparation, traffic matrix generation, and hardware selection into the federation solution. Prior federation solutions overlooked these aspects; for example, none recognized disaster preparation as a mandatory requirement. However, our experience, detailed in \cref{ss:functions}, demonstrates the practical necessity of these functions in production. Addressing all these issues together is a core novelty of GSP.

Moreover, while these functions may appear fragmented---risking a fragile, complex system stitched together from ad~hoc solutions---we show that, along with resource allocation and latency optimization, they can be unified under a single constrained optimization problem. This enables a systematic solution, as described in the next section.
}
\section{System Design} \label{SEC:DESIGN}

\begin{figure*}[]
    \centering
    \includegraphics[keepaspectratio,width=1.0\linewidth]{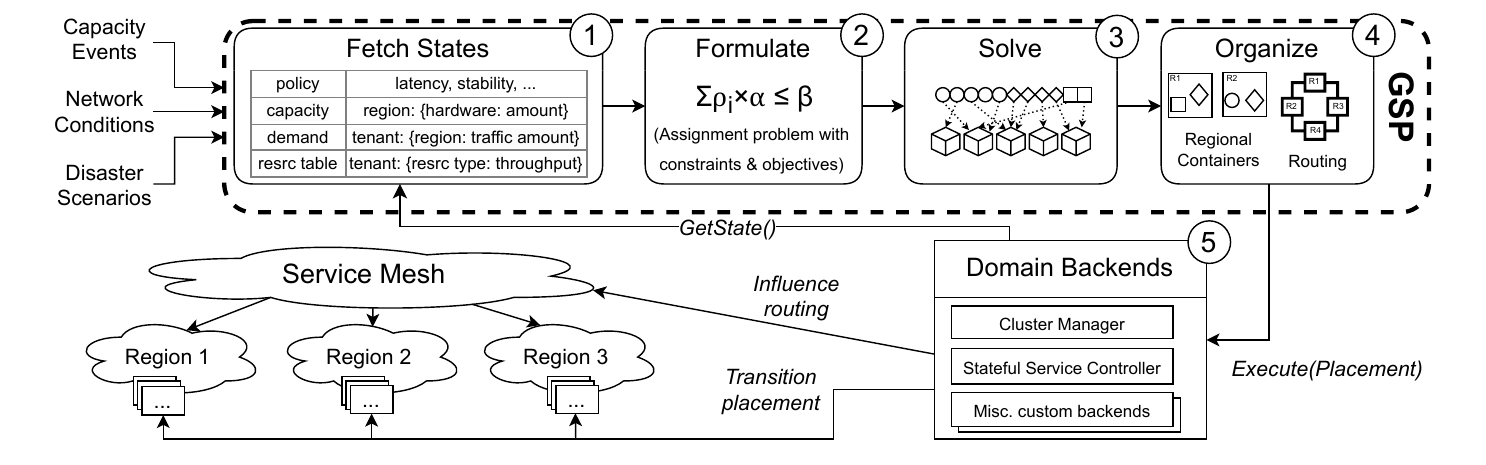}
    \caption{GSP architecture and workflow.}
    \label{fig:GSP-WORKFLOW}
\vspace{-1em}
\end{figure*}

We now present in detail how GSP works end-to-end. \sys runs both as a periodic reconciliation loop to adjust existing placements, and also on-demand in response to external events. 

\cref{fig:GSP-WORKFLOW} illustrates \sys's architecture and workflow:  
\circled{1}~All inputs are fetched, including tenant specifications, the current placement state, network conditions, available capacity, future capacity events (e.g., new hardware arrivals), and \DR scenarios. 
\circled{2}~\sys formulates an assignment problem with optimization objectives and constraints to determine how to place tenant replicas. \circled{3}~The assignment problem is solved using the \rebalancer~\cite{rebalancer}. \circled{4}~The solver output is organized into a placement that contains the new tenant assignments for each region, as well as the RPC traffic matrix for the service mesh. \circled{5}~The plan is transitioned into through a set of deployment backends, such as the Cluster Manager and the \SM.

\begin{figure}[] 
    \centering

\begin{lstlisting}[basicstyle=\fontsize{7pt}{7pt}\selectfont\sffamily,backgroundcolor=\color{white},language=Python,mathescape=true,frame=single]
interface Backend:
  State = GetState()
  Execute(Placement)
struct State:
  TenantSpecs: Tenant $\rightarrow$ TenantSpec 
  CurrentPlacement: Placement
  Supply: (Region,ContainerType) $\rightarrow$ Integer
struct Placement:
  Containers: (Tenant, ContainerType, Region) $\rightarrow$ Integer
  RoutingRatio: (Tenant, Label, SrcRegion, ServRegion) $\rightarrow$ Float
struct TenantSpec:
  Demand: (Tenant, Label, Region) $\rightarrow$ Integer
  MaxLatency: (Tenant, Label) $\rightarrow$ Duration
  Throughput: ContainerType $\rightarrow$ Integer 
\end{lstlisting}
    \caption{The interface for domain backends.}
    \label{fig:GSP-BACKEND-INTERFACE}
\vspace{-1em}
\end{figure}

\subsection{Placement Domains and Backends} \label{SS:Design:Backends}

Operators group related tenants into \emph{placement domains}, assigning them a shared capacity pool and associating each domain with a backend that manages its tenants. Each service in \cref{tab:Workloads}, such as \IPNext and \LaserNS, constitutes a distinct domain. For example, in \IPNext, a domain may group multiple models from a single product.

Pluggable domain backends enable seamless integration of global placement into existing cloud systems. Users continue deploying tenants as usual, while \sys refines placements by interfacing with these backends. \sys only adjusts placements for registered tenants, allowing incremental adoption. For example, MLInfer manages O(10,000) ML models, each of which can opt into GSP individually.

Domain backends implement the interface in \cref{fig:GSP-BACKEND-INTERFACE}. \sys calls \texttt{GetState()} to retrieve the current environment state, and after computing a new placement, invokes \texttt{ExecutePlan()} to update replica distributions and the routing matrix.
Most services use one of two standard domain backends. The first integrates with the Cluster Manager, deploying each tenant replica as a separate Linux container. The second integrates with the \SM to (1) deploy stateful, sharded services—often packing multiple tenants per container for efficiency—and (2) enforce safety invariants, such as maintaining a healthy Paxos quorum during transitions. Custom backends are also supported. For example, the MySQL backend manages database replication and migration.

\subsection{Placement Specifications} \label{SS:DESIGN:PLACEMENT-POLICIES}

Domain backends provide \sys with a tenant specification (\texttt{TenantSpec} in \cref{fig:GSP-BACKEND-INTERFACE}) for each of its tenants managed by \sys. 
The key placement parameters are as follows.

\para{Latency threshold.}Tenants specify a network round-trip time (RTT) threshold, and \sys places replicas to ensure each client’s nearest replica meets this requirement. RTT is measured at the network layer, excluding application processing time, since \sys only influences network latency. Typical RTT thresholds are regional (1 ms), zonal (20 ms), continental (70 ms), and global (200 ms).

\para{Throughput.} 
Each tenant provides a mapping of expected throughput for different container types. For example, a specific ML model may achieve 100 RPS on a container with four A100 GPUs, but 150 RPS on one with two H100 GPUs. \sys uses these mappings to determine the optimal resource allocation per region, ensuring sufficient replicas while minimizing total capacity across all tenants. GSP employs a Load Tester (similar to \cite{veeraraghavan2016kraken,servicelab,load-test-comparison}) to automatically measure and update these throughput values.

\para{Request labels.} \sys's placement policies support differentiating request labels (e.g., read vs. write) and assigning distinct latency thresholds to each label. For example, data stores can set stricter latency requirements for reads than for writes. Similarly, ML models may require lower latency for real-time inference requests than for offline batch inference.

\subsection{Generating the Placement Plan} \label{SS:Design:Formulation}

Due to space constraints, we provide only a high-level summary of the optimization problem formulation. Full details are available in the Appendix.

\sys models the joint optimization of tenant placement and RPC routing as an assignment problem, which it solves using the \rebalancer. This process produces a new placement configuration (\texttt{Placement} in \cref{fig:GSP-BACKEND-INTERFACE}). Specifically, for each \sys-managed tenant, the solver determines the number and types of containers to deploy in each region. The traffic matrix for the service mesh is then adjusted to align with the recommended container deployment quantities. These deployment and routing decisions are treated as output variables, which the solver computes while optimizing the \emph{objectives} and satisfying the \emph{constraints}.

Formulating our joint optimization problem faces two challenges. First, with two sets of entities to optimize---tenant placement and traffic routing---how can a single representation of bins and objects capture both simultaneously? Second, since the decision variables are binary (0 or 1), how can continuous demands, such as 1028.5 RPS, be represented?

\para{Placing traffic objects.} We address both challenges by discretizing  traffic originating from each region into a set of \emph{traffic objects}. For instance, 1028.5 RPS can be divided into 10 traffic objects, each representing 102.85 RPS. The number of traffic objects reflects a trade-off between precision, which favors fine-grained objects, and solving time, which favors fewer objects. 

Traffic objects are assigned to \emph{resource bins}, each representing a container type (e.g., A100 or H100 GPUs) in a destination region. The \emph{throughput map} (\cref{fig:GSP-BACKEND-INTERFACE}) specifies how many requests can be served by  each container type, matched to traffic object size. For example, 102.85 RPS can be supported by containers with either one H100 or two A100 GPUs. Traffic objects of the same request type may be assigned to different container types, allowing an ML model to use a mix of H100 and A100 GPUs. The solver simultaneously determines tenant placement and the routing matrix when mapping traffic objects to resource bins.

\para{Minimize hardware cost.} \sys's primary objective is to minimize the total number of containers deployed for all tenants across all regions. To ensure latency SLOs are met, it assigns traffic only to resource bins in regions that satisfy each tenant’s maximum latency requirements.

\para{Disaster readiness (DR).} 
A disaster is defined as the catastrophic failure of an entire datacenter region. \sys ensures that placements are disaster-ready, enabling products to meet their SLOs even during a disaster. If a disaster occurs, traffic is rerouted from the failed region to others, which must handle the additional load. To prepare, \sys reserves DR buffers in each region. These buffers run lower-priority workloads under normal conditions but are reprioritized for production workloads during a disaster. Some services choose a lower SLO during disasters to reduce DR buffers.

Stateful services often use a primary-secondary replication scheme, where the primary handles writes and bears a heavier load. To maintain write availability during a disaster, a healthy secondary must be promoted to replace a failed primary. Instead of making this decision reactively, \sys pre-selects a standby secondary, enabling immediate promotion when needed. Since the system can tolerate one replica loss without compromising durability, \sys delays replica replenishment. If the failure persists, it adds replicas to restore redundancy.

Given $n$ regions, there are $n$ possible scenarios corresponding to the failure of each individual region. \sys simulates these $n$ disaster scenarios, ensuring that in all scenarios, the new placement has sufficient DR buffers and the standby primaries are evenly distributed across regions to achieve a reasonable load balance. Load balance is achieved through a secondary optimization goal that minimizes the average container count in each region.

\para{Reducing cross-region traffic.} For certain services, \sys explicitly minimizes cross-region traffic. In our data-stream-processing platform, a publisher must send data across regions $L$ times if  $L$ consumers are spread across $L$ regions. GSP, by co-locating consumers in $S$ regions ($S \leq L$, ideally $S=1$), reduces cross-region transmissions to $S$, subject to other constraints. Stream processing is a major consumer of our cross-region bandwidth, and GSP cuts this traffic by up to 90\%.

When relocating MySQL or key-value databases across regions, GSP prioritizes placement quality over reducing cross-region traffic. To prevent network congestion, it throttles these moves. As these moves are usually optimizations, they can take time to complete when throttled.

\para{Data Sovereignty.} Operators can impose hard placement constraints required by law, which are encoded directly into the optimization problem. For example, GSP can ensure that a tenant’s data resides only within the US or the EU.

{

\subsection{Executing the Placement Plan} \label{SS:DESIGN:EXECUTION-PLAN}

The solver's output specifies the desired placement: the replica count per tenant per region, the container type for each tenant replica, and the routing matrix. To transition from the current placement to the new one, \sys derives a set of \emph{moves}, each representing either an \emph{upsize} (adding replicas) or a \emph{downsize} (removing replicas) in a region.

\sys organizes moves into a dependency graph to enforce execution order. It first performs upsize moves, then updates the routing matrix, and finally executes downsize moves, ensuring sufficient capacity and correct routing at each step. This sequence is applied independently for each tenant.

To execute moves, \sys calls the placement domain's \texttt{ExecutePlan()} method. Based on the domain configuration, \sys manages execution pace and double occupancy---balancing speed, safety, and temporary capacity by limiting how many replicas are added before dropping existing ones. 

\para{Load balancing.} When routing requests to a \sys-managed tenant, the service mesh uses the \sys-generated routing matrix. By default, it sends RPCs to the nearest replica, using distant replicas only if local ones are overloaded. However, this approach can cause RPC errors during temporary load spikes, as it may conflict with \sys's joint placement and routing optimization—especially for latency-tolerant tenants, where \sys may intentionally place fewer nearby replicas to conserve hardware. In these cases, it is preferable to distribute RPCs across distant replicas as long as latency SLOs are met.
To achieve this, \sys instructs the service mesh to randomly select a qualified region, weighted by the tenant's allocated capacity in each region.

\subsection{Fault Tolerance and Defense in Depth} \label{sec:fault}

GSP operates in the cloud's control plane and is not on the critical path for serving user requests. If GSP becomes unavailable, services continue using their last known configurations (e.g., service placements and routing matrices). Although these configurations may become suboptimal over time due to workload changes, services remain operational. During prolonged outages, operators can intervene directly via the cluster manager, service mesh, or other tools. When GSP recovers, it re-optimizes services based on the latest state information. If GSP fails in the middle of executing a placement plan, each step’s intermediate state is saved in a database. Upon recovery, GSP inspects the database and resumes execution from the last completed step.

GSP employs a defense-in-depth approach with multiple safety mechanisms to prevent the amplification of automation malfunctions. First, it can cap the number of placement changes permitted in a new placement plan. Second, even when changes remain within this limit, GSP throttles execution—controlling the rate at which replicas are added or removed—to ensure smooth transitions. Third, if a bug causes GSP to propose an unusually high number of changes, throttling automatically slows execution, providing time for automated detection through service metrics and for manual intervention. Finally, GSP’s output-validation logic checks each plan for invariant violations, such as ensuring quorum is maintained in quorum-based services.

For services with a primary-secondary setup (e.g., a replicated database), where the primary handles critical roles such as write operations, domain backends safely relocate the primary by first demoting the old primary and then promoting a secondary, ensuring only one primary exists. To prevent RPC errors and dropped requests, the old primary forwards in-flight requests to the new primary.

In addition to the safety mechanisms provided by GSP, some domain backends implement extra safeguards. For example, for strongly consistent databases  such as MySQL, domain backends leverage their real-time view of the service state (e.g., quorum membership and health status) to validate conditions before applying changes requested by GSP.
\section{Evaluation} \label{sec:Eval}

Our evaluation attempts to answer the following questions:
\begin{itemize}

\item How often does GSP detect deployments that violate SLOs or other constraints, and what are the causes? (\S\ref{SS:EVAL:violation})

\item Is GSP effective in fixing deployment violations?(\S\ref{SS:EVAL:fix})

\item Is GSP effective in saving hardware capacity?
(\S\ref{SS:EVAL:savings})

\item Can GSP jointly optimize global RPC routing (\S\ref{SS:EVAL:traffic}), disaster preparedness (\S\ref{SS:EVAL:DR}), and hardware selection (\S\ref{SS:EVAL:hardware})?

\ignore{
\item Is GSP effective in optimizing global RPC routing? (\S\ref{SS:EVAL:traffic})

\item Is GSP effective in optimizing disaster preparedness? (\S\ref{SS:EVAL:DR})

\item Is GSP effective in optimizing hardware selection?  (\S\ref{SS:EVAL:hardware})
}

\item Is GSP sufficiently scalable to manage a large cloud?(\S\ref{SS:EVAL:PerfScale})

\end{itemize}

\subsection{Detection of Deployment Violations} \label{SS:EVAL:violation}

\begin{figure}[b!]
    \centering
    \includegraphics[keepaspectratio,width=\figshrink\columnwidth]{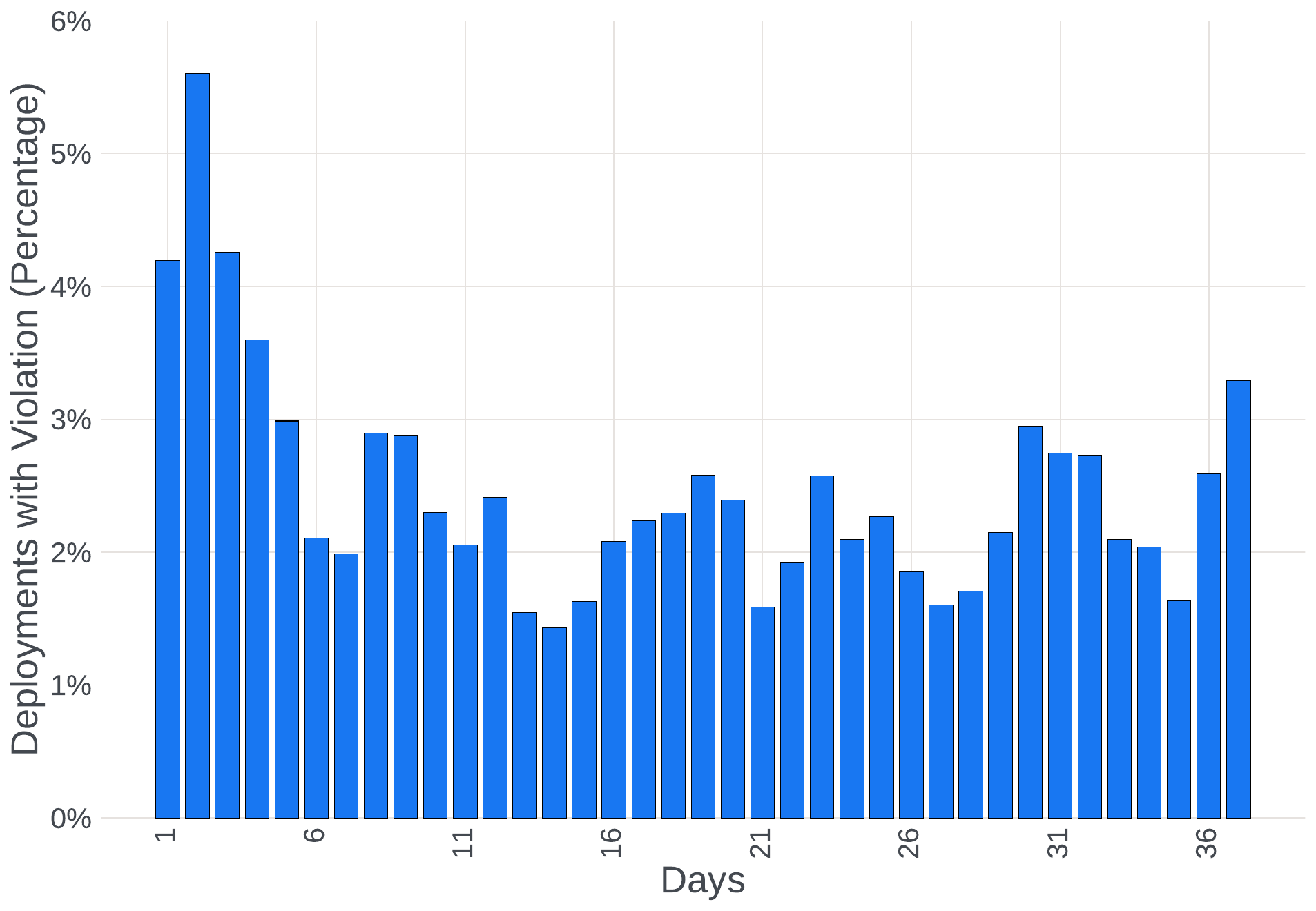}
    \caption{Percentage of violating deployments among all deployments reviewed by GSP.}
    \label{fig:SolverRequiresFixing}
\end{figure}

Both demand patterns and capacity supplies change frequently, causing tenants that were previously in SLO compliance to become non-compliant. Without \sys, service operators would detect and resolve these issues manually. \sys automates this process by periodically reviewing tenant deployments and correcting any violations. On average, \sys reviews approximately \ReviewedPPlans global deployments daily, with most tenant deployments being reviewed multiple times each day. \cref{fig:SolverRequiresFixing} shows that, over a \Stat{$36$}-day period, a median of \Stat{2.26\%} of deployments reviewed by \sys violate certain constraints. This demonstrates that the capacity allocated to services is tight and that service placements require continuous optimization to stay within this tight budget in the face of constant changes.

\cref{fig:FixEventTrigger} breaks down the causes of violations into either changes in demand patterns or changes in capacity supply. Both of these are significant contributors to deployment violations, highlighting the importance of incorporating both factors during placement. 
The unpredictability of violations requires \sys to review placements frequently.

\begin{figure}[t!]
    \centering
    \includegraphics[keepaspectratio,width=1.0\columnwidth]{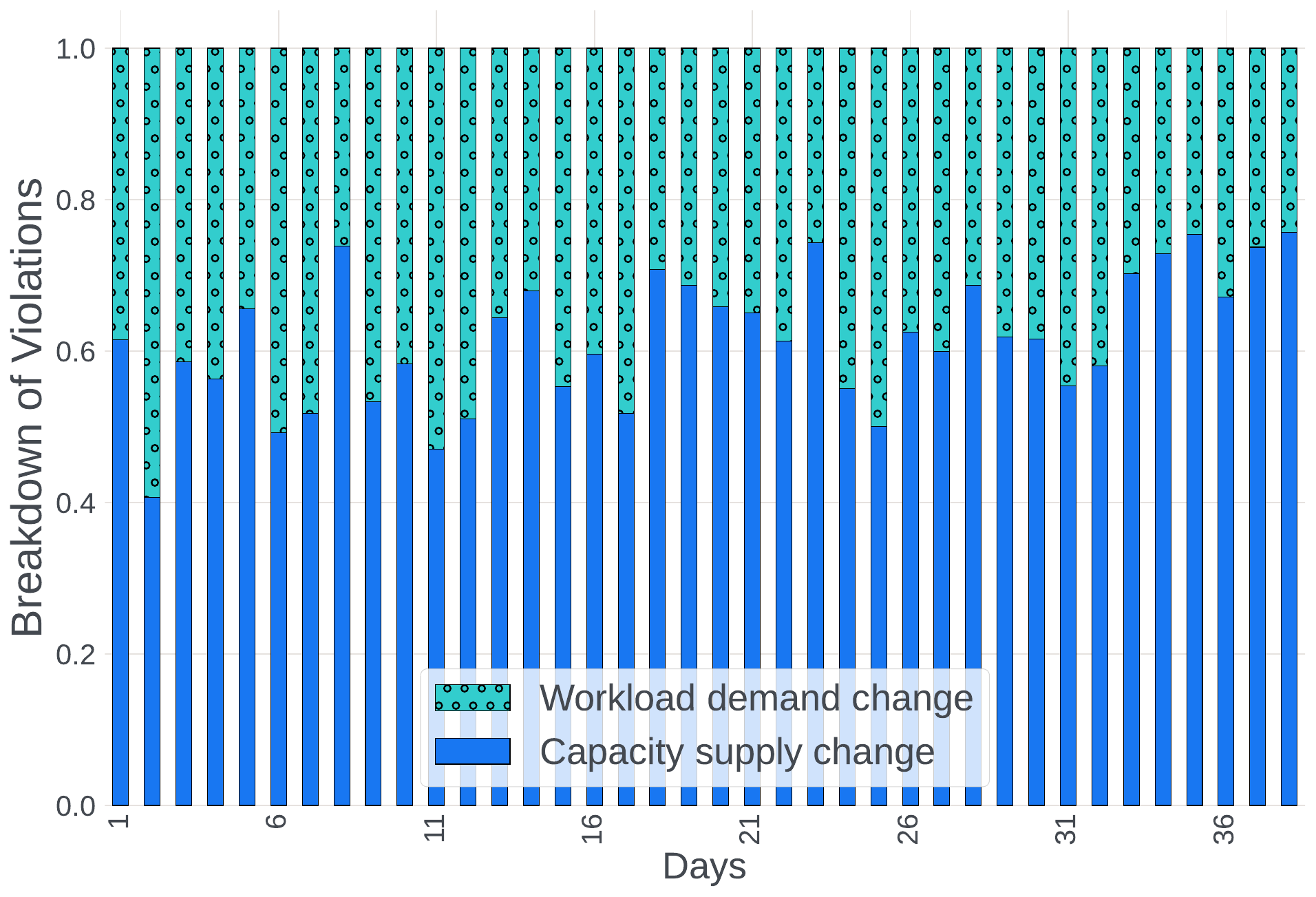}
    \caption{Breakdown of deployment violation causes: \mbox{workload} demand change versus capacity supply change.}
    \label{fig:FixEventTrigger}
\end{figure}

\ignore{
\begin{figure}
    \centering
    \includegraphics[keepaspectratio,width=\columnwidth]{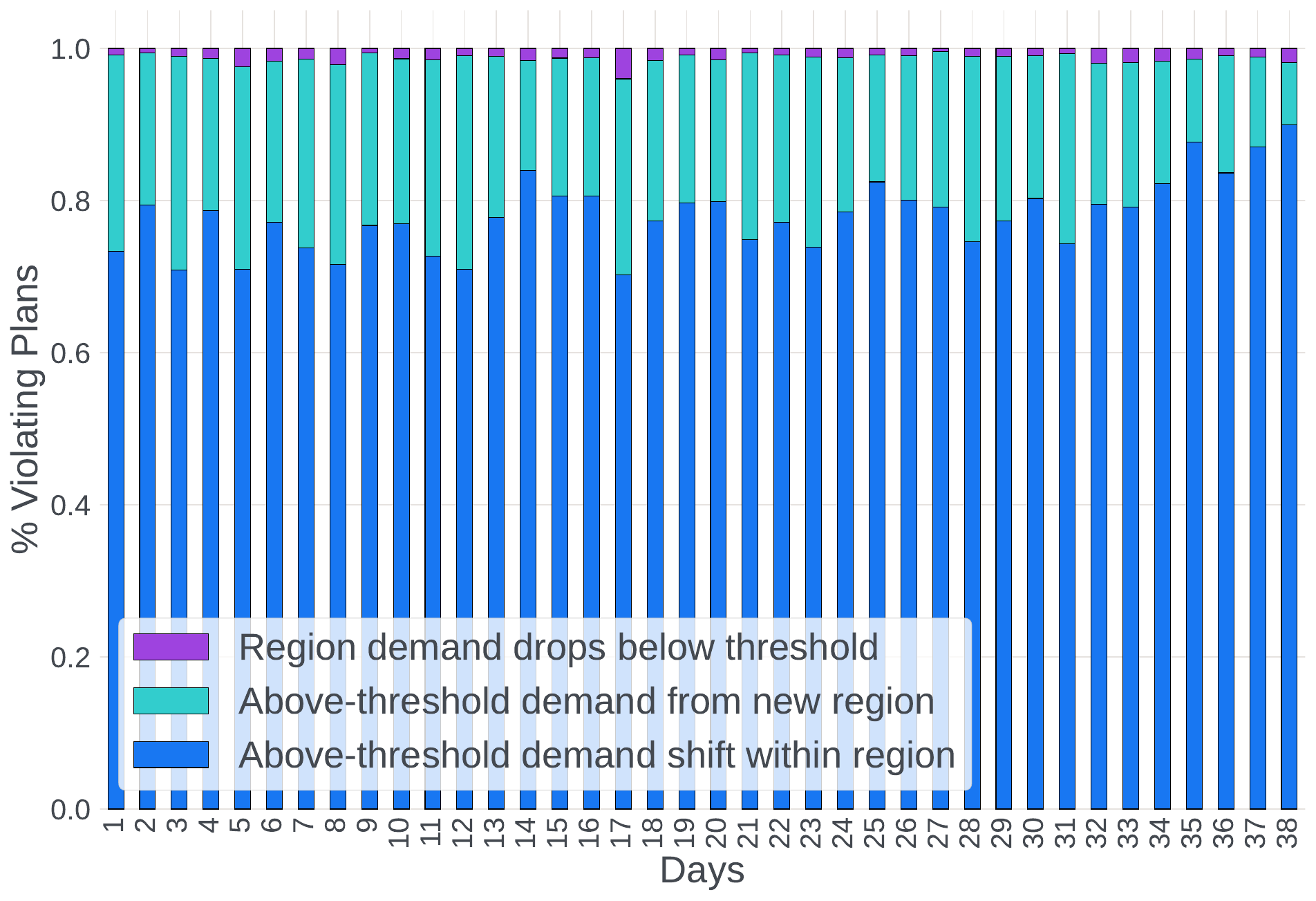}
    \caption{Breakdown of workload demand changes triggering violations, by comparing with demand from previous \sys cycles.
    }
    \label{fig:FixEventCapacityBreakdown}
\end{figure}

\Cref{fig:FixEventCapacityBreakdown} further breaks-down cases where \sys discovers a placement violation caused by changes in the workload's global demand. For each such case, we compared the current demand examined by \sys to those of previous \sys cycles. Using $1\%$ of all global demand as a threshold, we classify the workload demand change into three cases: (1) Above-threshold demand shift within region, (2) above-threshold demand from new region, and (3) region demand drops below threshold. In the first case, comparing to the last cycle, the set of regions from which demand is originating didn't change, but within these regions an above-threshold change happened. In the second case, a region that previously didn't do so, now generates significant demand. In most cases, this does not mean that this region did not generate any demand, but that this increasing demand could no longer be served by the existing placement. The third case, a region that previously generated significant demand drops below the threshold, triggering a soft violation as used capacity could be minimized to save \costs. The first case is the most common, constituting a median of $78\%$ , followed by $20\%$ and $1.1\%$ for the second and cases respectively.}

\begin{figure}[b!]
    \centering    \includegraphics[keepaspectratio,width=1.0\columnwidth]{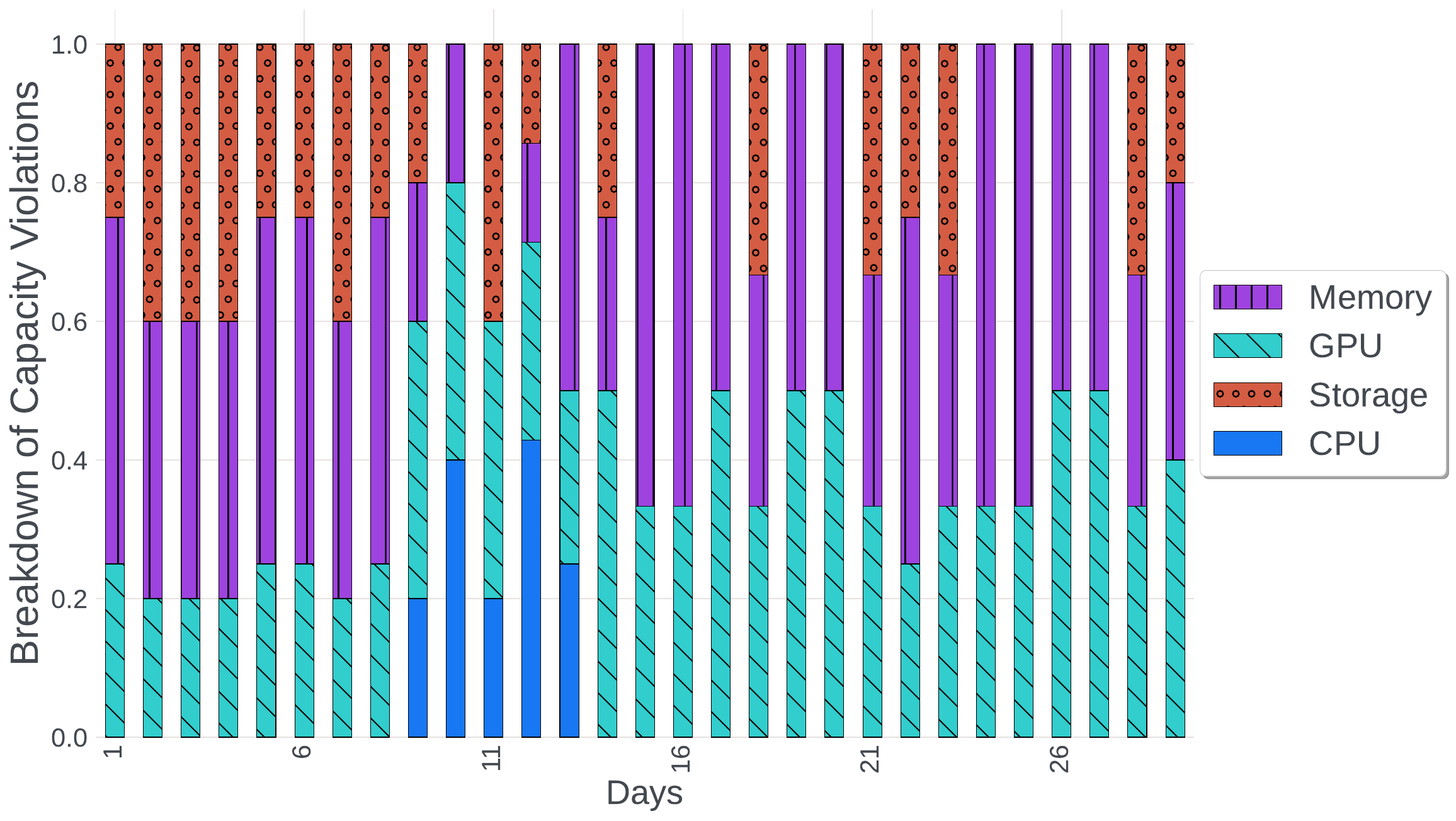}
    \caption{Breakdown of deployment violation caused by bottleneck resources.}
    \label{fig:FixEventCapacityBreakdown}
\end{figure}

\cref{fig:FixEventCapacityBreakdown} shows the causes of deployment violations by bottleneck resource. Memory is the primary bottleneck (average $42.4\%$), followed by GPU ($33.9\%$) and storage ($18.5\%$), with CPU being the least constrained ($5.1\%$). This reflects that GSP-managed services are primarily complex stateful and ML services, which were prioritized for onboarding due to the greater benefits they gain from GSP compared to simpler CPU-bound services like web servers. The ratios in \cref{fig:FixEventCapacityBreakdown} fluctuate daily, and as more services are onboarded, these ratios may shift. However, GSP's flexibility ensures it can handle various bottleneck resources. By using a principled optimization method (the assignment problem), GSP can easily accommodate new resource types by adding constraints and optimization objectives. This offers a clear advantage over hand-crafted heuristics for supporting different resource types, which require continuous adjustments and often become too complex and brittle to evolve over time.

\subsection{Fixing Deployment Violations} \label{SS:EVAL:fix}

When \sys detects a violating deployment, it generates a new deployment plan that resolves the violation. Multiple tenants may share a common capacity pool, and if capacity is abundant, the deployment change may affect only the violating tenant. However, when capacity is tight, the deployment plan might also require adjustments to the currently compliant tenants. Moreover, even when tenants are compliant, \sys may recommend a better deployment plan to reduce hardware usage or improve load distribution.

We measure the distribution of \emph{moves} required to repair a violating tenant placement. A move is a single node in the tenant's execution graph, such as increasing or decreasing the number of replicas in a region for a hardware type. Migrating replicas between regions requires two moves: adding replicas in the target region and then dropping the corresponding replicas in the source region.

\cref{tab:SolverMoves} presents the distribution of moves for a \Stat{$36$}-day period. The median is low across all domains, suggesting that most deployment violations can be addressed with changes scoped to one or two regions. However, the 99th percentile (P99) is high for most services, demonstrating \sys's capability of orchestrating complex changes to achieve an optimal placement. For instance, when a new GPU type becomes available, a new tenant is introduced, or a tenant's specification is updated, GSP may need to make changes across multiple regions involving multiple hardware types.

\begin{table}[] 
\centering
\resizebox{\tabshrinkMore\columnwidth}{!}{%
\begin{tabular}{|c|c|c|l|c|}
\hline
\textbf{Domain} & \textbf{Average} & \textbf{Mean} & \textbf{P90} & \textbf{P99} \\ \hline
\IPNextNS.ads        & 3.3              & 2             & 4             & 16           \\ \hline
\IPNextNS.ip         & 1.3              & 1             & 4             & 8            \\ \hline
MySQL.udb         & 1.5              & 1             & 2              & 3            \\ \hline
MySQL.msg         & 1.1              & 1             & 1             & 2            \\ \hline
\LaserNS .flash       & 2.2              & 1             & 5             & 14           \\ \hline
\LaserNS.mem         & 4.6              & 1             & 4             & 13           \\ \hline
\LaserNS.realtime    & 2.0              & 1             & 3             & 12           \\ \hline
\GalileoNS.flash     & 2.8              & 2             &  4            & 10           \\ \hline
\end{tabular}%
}
\caption{Change steps needed to fix a deployment violation.
\IPNextNS.ads and \IPNextNS.ip use separate capacity pools.
}
\label{tab:SolverMoves}
\end{table}

\subsection{Reducing Replicas to Save Hardware Capacity} \label{SS:EVAL:savings}

\ignore{
\begin{figure*}
\begin{subfigure}{.48\textwidth}
    \centering
    \includegraphics[trim={0cm 0pt 0 0pt}, clip,keepaspectratio,width=.9\linewidth]{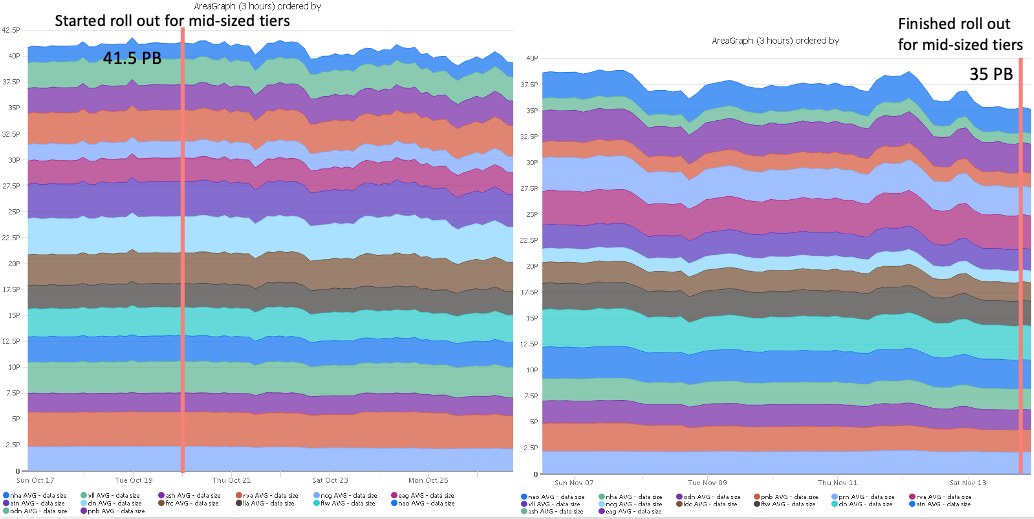}
    \caption{Laser's total data-usage.}
    \label{fig:LaserOnBoardValueCap}
\end{subfigure}%
\begin{subfigure}{.48\textwidth}
  \centering
    \includegraphics[trim={0cm 0pt 0pt 50pt},keepaspectratio,width=.9\linewidth]{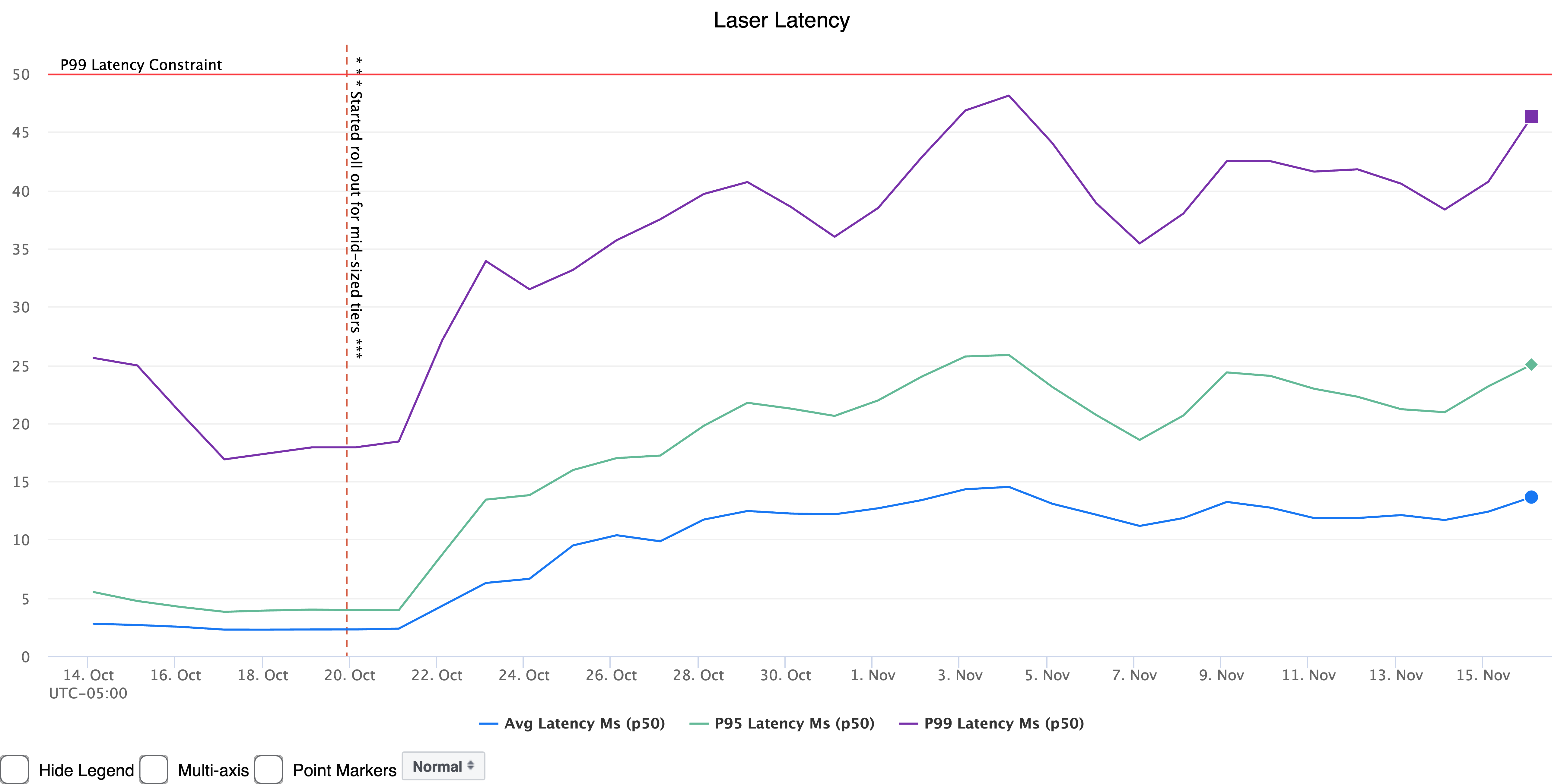}
    \caption{Laser's latency statistics.}
    \label{fig:LaserOnBoardValueLatency}
\end{subfigure}
\caption{As Laser's latency-insensitive services are on-boarded to \sys, services are reduced from a full (all regions) to partial regional replication, leading to overall data size shrink. While latency is affected, it remains within the \operator's SLO of 50ms.}
\label{fig:LaserOnBoardValue}
\end{figure*}
}

\begin{figure}
    \centering
    \includegraphics[keepaspectratio,width=0.9\columnwidth]{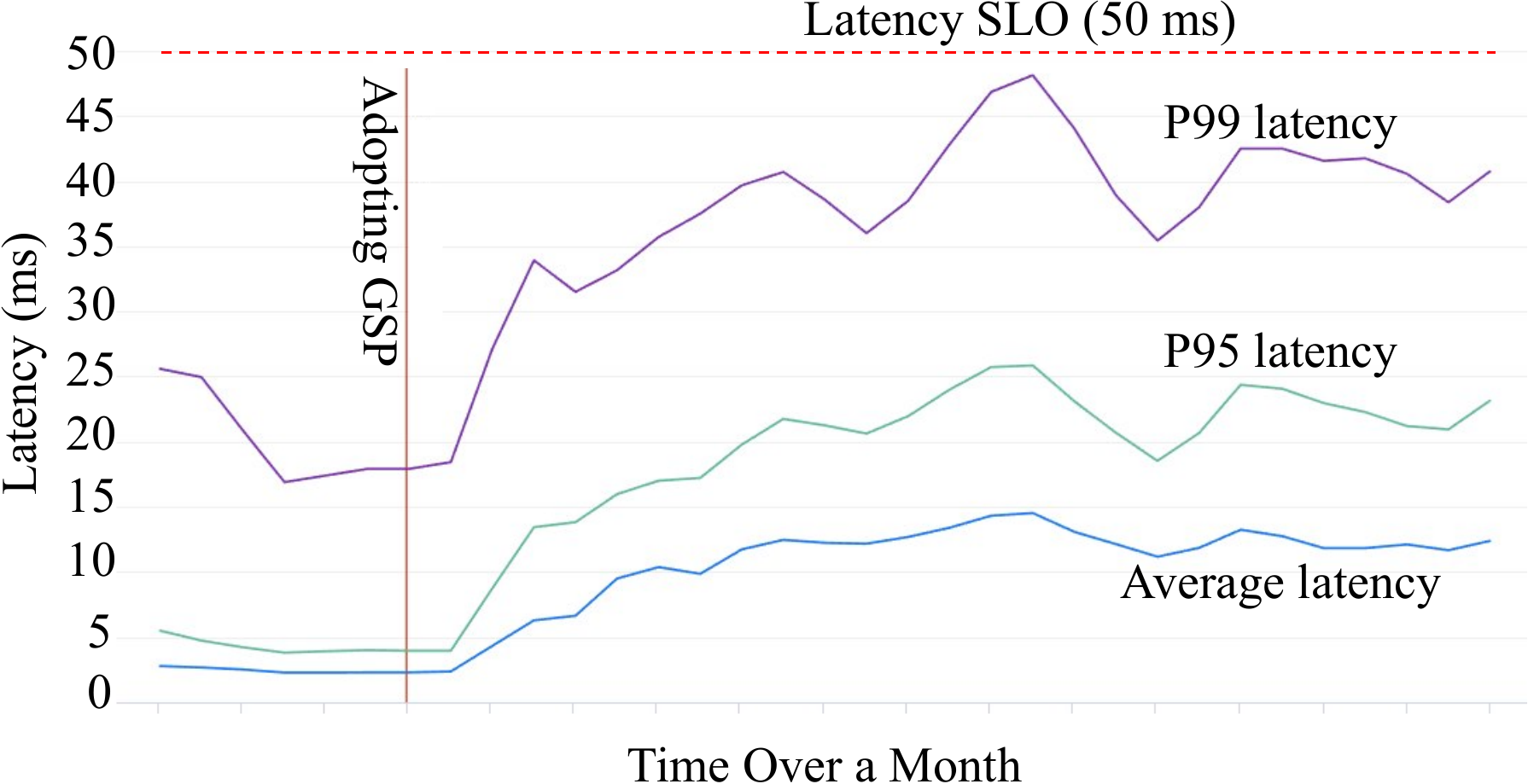}
    \caption{\Laser latency before and after adopting GSP.}
    \label{fig:LaserOnBoardValueLatency}
\end{figure}

\ignore{
\begin{figure}
    \centering
    \includegraphics[width=1\linewidth]{Figures/laser/laser_flash_data_load_by_num_regions.pdf}
    \caption{Data size breakdown by region spread of tenants}
    \label{fig:laser-data-stat}
\end{figure}

\begin{figure}
    \centering
    \includegraphics[width=1\linewidth]{Figures/laser/laser_flash_cpu_load_by_num_regions.pdf}
    \caption{CPU usage breakdown by region spread of tenants}
    \label{fig:laser-cpu-stat}
\end{figure}
}

\paragraph{\LaserNS.} We share our experience onboarding \Laser onto GSP to highlight the benefits in hardware savings. \Laser hosts O(10,000) tenants, serving billions of queries per second from O(100) petabytes of key-value data stored on SSDs or in memory. Some tenants are latency-sensitive, with an SLO of 1ms, as they are on the critical path for serving nearly every request for products with billions of users, while most tenants can tolerate longer latency.

Before \Laser was onboarded to \sys, it was infeasible to individually optimize the deployments of O(10,000) tenants, so each tenant was replicated across all regions. Because each replica of a \Laser tenant has a fixed baseline overhead (the space or memory required to store the key-value table), this approach scaled poorly with the number of regions, as individual regions no longer had enough traffic to fully utilize even a single tenant replica. 

We first onboarded \Laser tenants that have a P99 latency SLO of 50ms or greater. This represented 65\% of \Laser's tenants, and 22\% of its data. Prior to onboarding, each tenant was replicated across 16 regions, and \sys reduced the average replication factor down to 5, cutting server usage by 69\%. \cref{fig:LaserOnBoardValueLatency} shows tenant latency characteristics before and after onboarding to \sys. As expected, average latencies increased due to reduced replication. However, tenant replicas were strategically placed to ensure that P99 latencies stayed within the 50ms SLO. Thus, \sys was able to reduce hardware usage while maintaining tenant latency SLOs.

\begin{figure}[] 
    \centering
    \includegraphics[width=0.85\columnwidth]{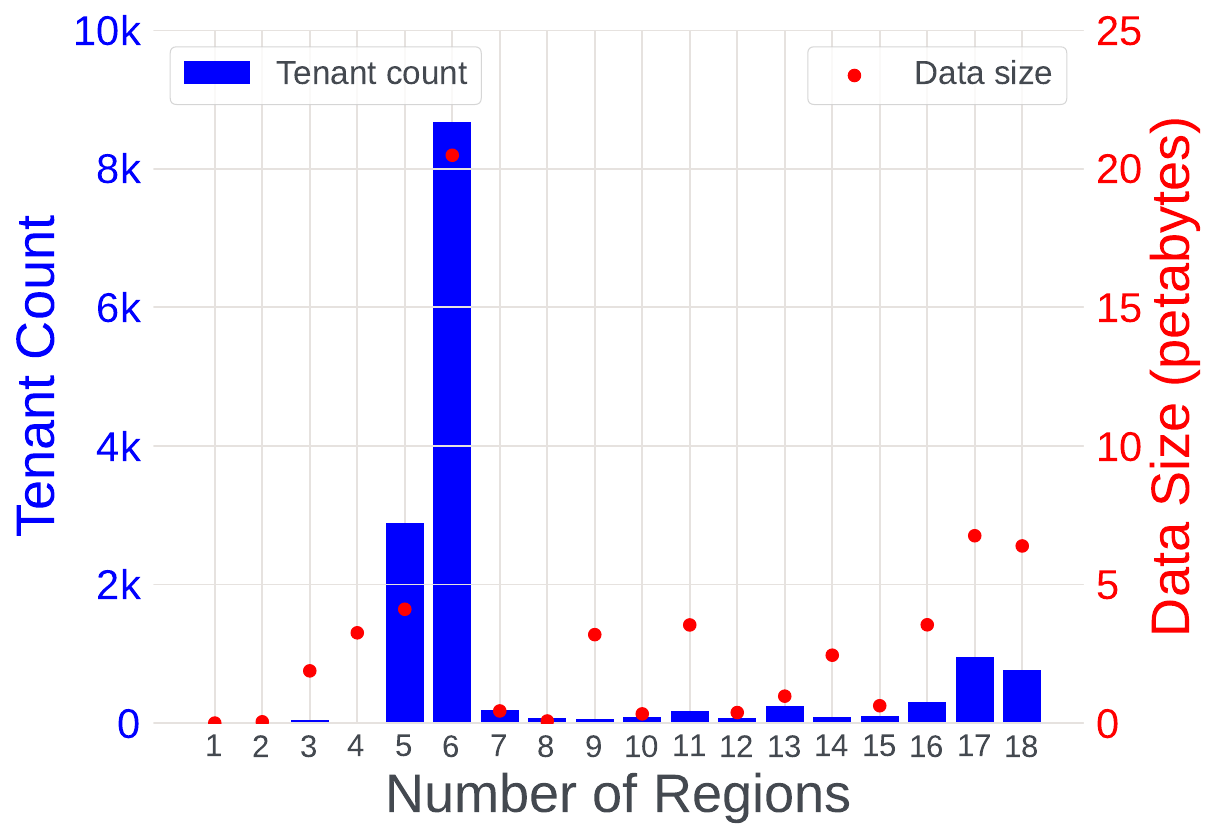}
    \caption{\LaserNS's deployment regions, broken down by tenant count (blue bars) and data size (red dots).}
    \label{fig:laser-tenant-date-stat}
\end{figure}

We later completed onboarding all \Laser tenants onto \sys. \cref{fig:laser-tenant-date-stat} shows the distribution of the number of regions to which tenants are deployed: 78.4\% of tenants are deployed to only five or six regions, as their SLOs can tolerate cross-region latencies, and there is insufficient demand to deploy them more widely. In contrast, a small fraction of tenants are deployed to 17 or 18 regions, as their very tight latency SLOs disallow cross-region access. This high variation in replica count indicates that GSP is effective in adjusting replica counts to meet SLOs. Overall, GSP has reduced \Lasers capacity usage by O(10,000) servers without compromising reliability or latency SLOs.

\begin{figure}
    \centering
    \includegraphics[keepaspectratio,width=0.9\columnwidth]{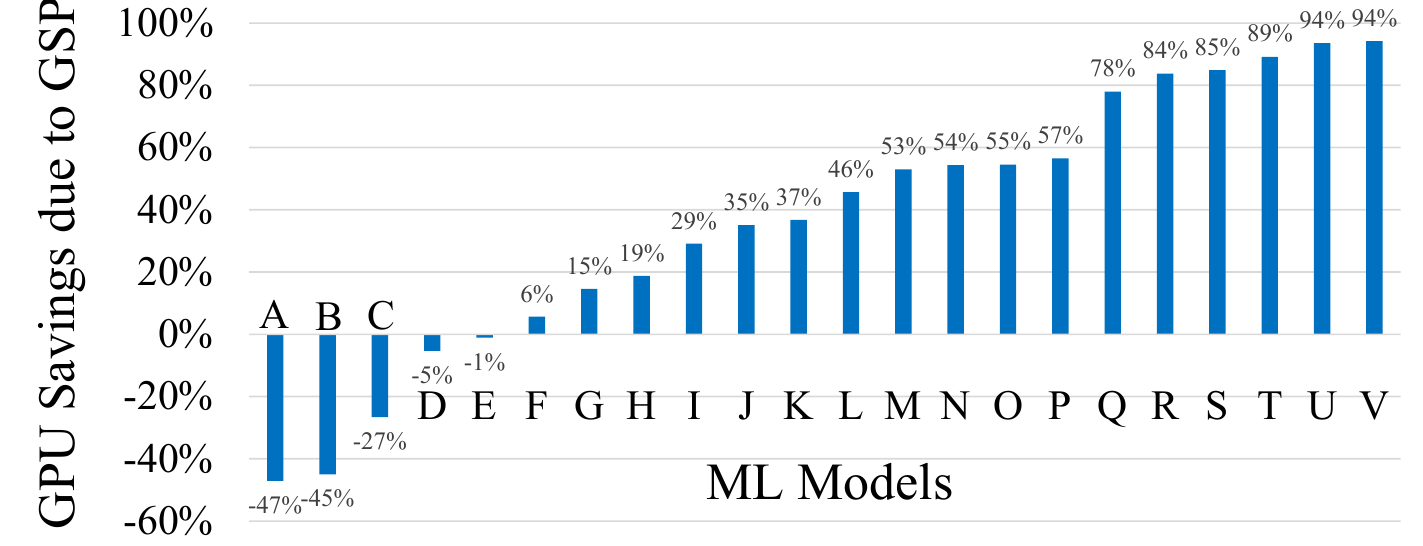}
    \caption{GPU savings for \IPNext due to GSP.}
    \vspace{-1em}
    \label{fig:ipnext-savings}
\end{figure}

\paragraph{\IPNextNS.} We similarly studied \IPNext capacity usage before and after onboarding 22 ML models. Before onboarding, developers manually determined each model's replica count and region placement based on monitoring data; after onboarding, GSP automated these tasks. The models were onboarded over a 3-month period, and since user traffic demand changes frequently, we normalized GPU usage by total demand. \cref{fig:ipnext-savings} shows that GSP reduced GPU usage for most models: positive values indicate GPU savings, while negative values indicate increased GPU usage. The median GPU savings was 41\%, with the largest saving at 94\%. In total, GSP saved 1,408 GPUs for these 22 models.

Five models (A–E) increased GPU usage after onboarding due to prior undersizing. Before onboarding, they lacked sufficient buffers for continuous deployment, causing overloads during software updates. They also lacked buffers and for short-term organic growth, leading to SLO violations during small load surges. Overall, these results show that GSP addresses complex operational factors, improves service reliability, and enables capacity savings.

\subsection{Global RPC Routing} \label{SS:EVAL:traffic}

GSP jointly optimizes service placement and RPC routing in a unified problem formulation. We conducted a large-scale A/B test in production to evaluate the effectiveness of this approach. By default, \metas service mesh operates reactively, observing deployed service replicas and collecting load information to compute the global traffic matrix, referred to as the \emph{default traffic matrix}. As described in \cref{SS:Design:Formulation}, GSP simultaneously computes both a service placement plan and a routing plan that aligns closely with the service placement. We call this the \emph{GSP-optimized traffic routing matrix}, and the service mesh uses this matrix for \sys-managed tenants.

The A/B test targeted the 60 most frequently overloaded \Laser tenants. The 10 most frequently overloaded tenants each process over one million requests per second. In our experiment, we split the traffic for these tenants, routing half using the default traffic matrix, and the other through the GSP-optimized matrix. The experiment was conducted over a 30-day period. \cref{fig:laser-error} shows the reduction in RPC errors due to the GSP-optimized matrix: the median reduction across 60 tenants is 23\%. One tenant, processing over 3 million requests per second, achieved an 82\% reduction. There were four outliers that experienced increased RPC errors when using the GSP-optimized matrix. We later traced these errors to logging issues or bugs that have since been resolved.

The default traffic matrix serves as a high-quality baseline: it is generated by a greedy algorithm that has been tuned over the course of a decade to reliably handle tens of billions of RPCs per second. GSP's superior performance demonstrates that jointly optimizing RPC routing and service placement, combined with formal optimization methods like the assignment problem, yields significant benefits that surpass those achievable through tuning greedy routing algorithms in isolation.

\begin{figure}[] 
    \centering
    \includegraphics[width=0.95\columnwidth]{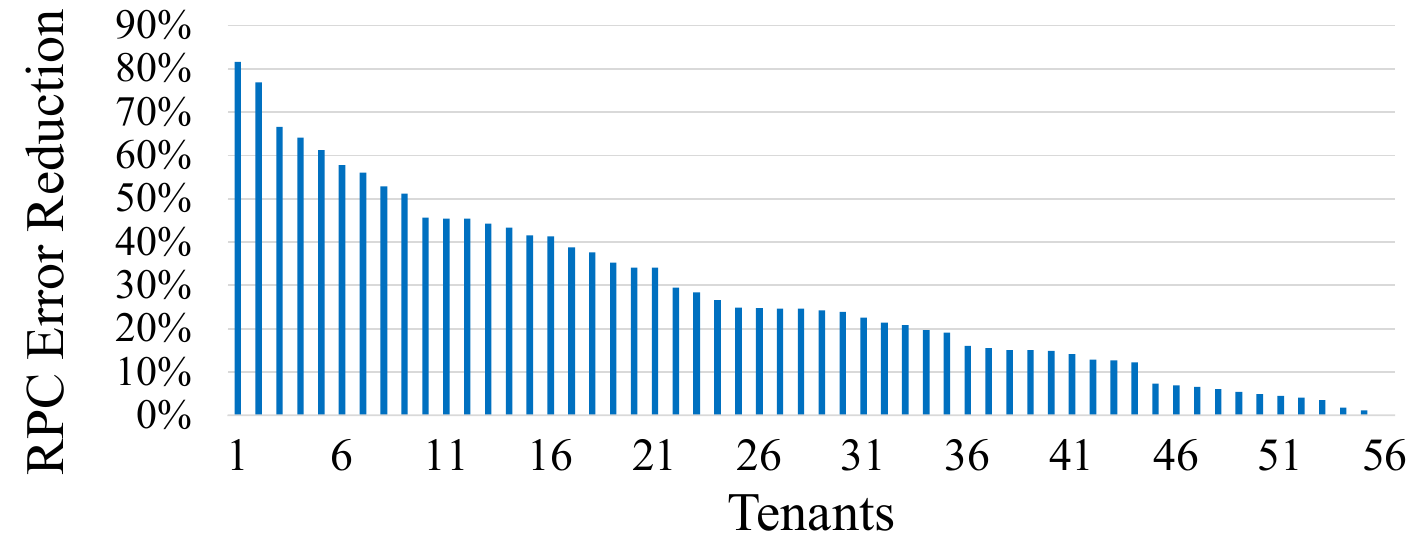}
    \caption{\LaserNS's RPC error reduction  attributed to the \mbox{GSP-optimized} traffic matrix.}
    \label{fig:laser-error}
\end{figure}

\subsection{Disaster Preparation}\label{SS:EVAL:DR}

\begin{figure}[] 
    \centering
    \includegraphics[keepaspectratio,width=1.0\columnwidth]{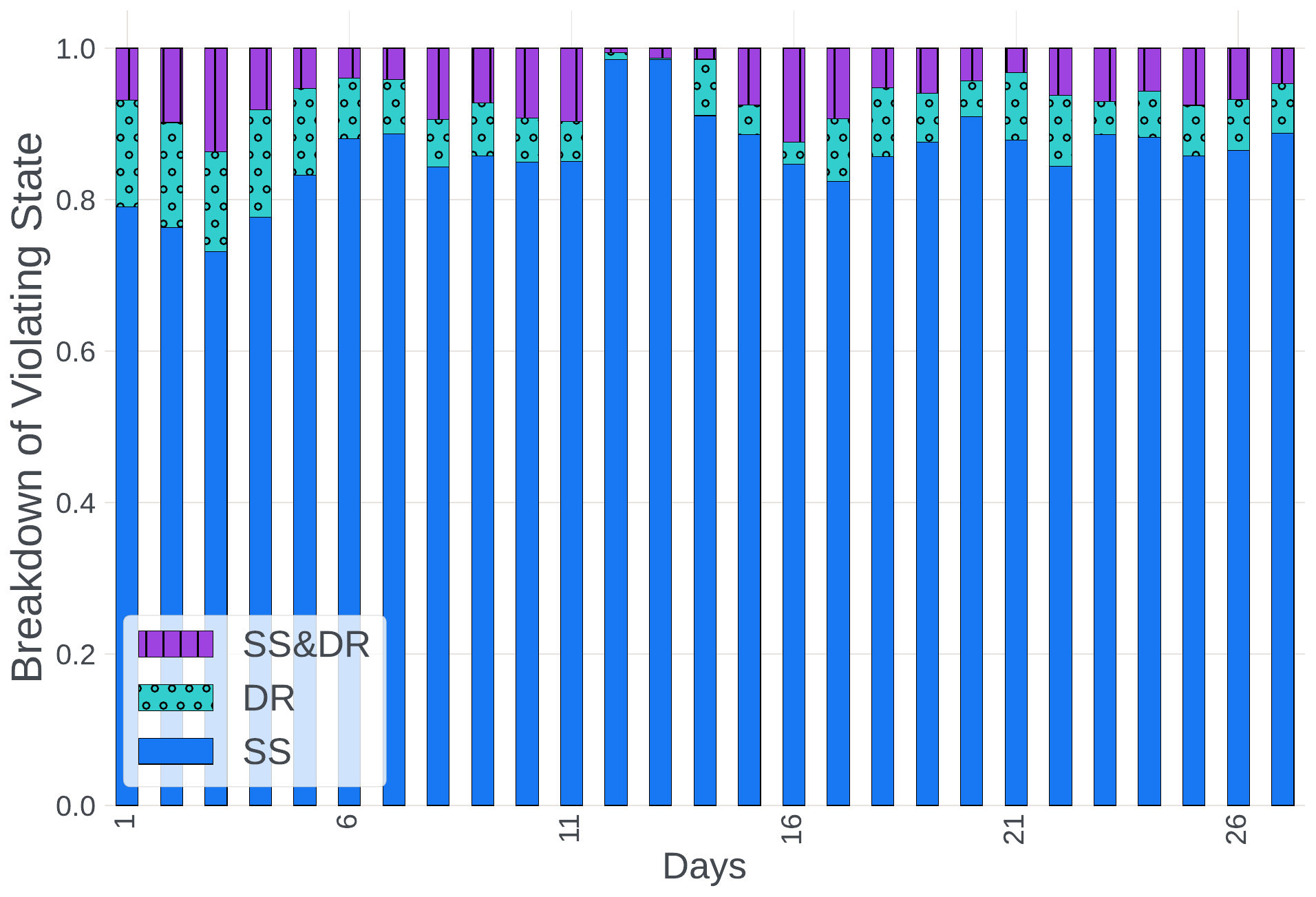}
    \caption{Breakdown of deployment violations: disaster recovery (DR) versus steady state (SS). ``SS\&DR'' indicates violations in both the SS and DR plans of a deployment.}
    \label{fig:DRSSBreakdown}
\end{figure}

GSP ensures that service placements meet SLOs and constraints both during steady state (SS) and disaster recovery (DR) events, such as catastrophic regional failures. \cref{fig:DRSSBreakdown} shows violations of SS and DR plans. The average breakdown over a 27-day period was $86.1\%$ SS, $7.3\%$ DR, and $6.6\%$ both. Thus $13.9\%$ of violations involve the tenant's DR plan, highlighting the importance of addressing DR compliance in service placement---an aspect overlooked in prior studies. GSP proactively makes placement changes even if only the DR state is projected to have a violation.

To illustrate the impact of DR planning, consider the example of the MySQL.udb domain, which hosts nearly 200,000 tenants. Each tenant has one primary MySQL replica and typically six secondary replicas. The primary handles writes and therefore bears a higher load. During a DR event, primaries must be quickly relocated to restore write availability. GSP's DR plan precomputes a fallback region for each tenant, from which a secondary replica is promoted to primary during DR events.

\begin{figure}[]
\begin{subfigure}{.48\columnwidth}
    \centering
    \includegraphics[keepaspectratio,width=\columnwidth]{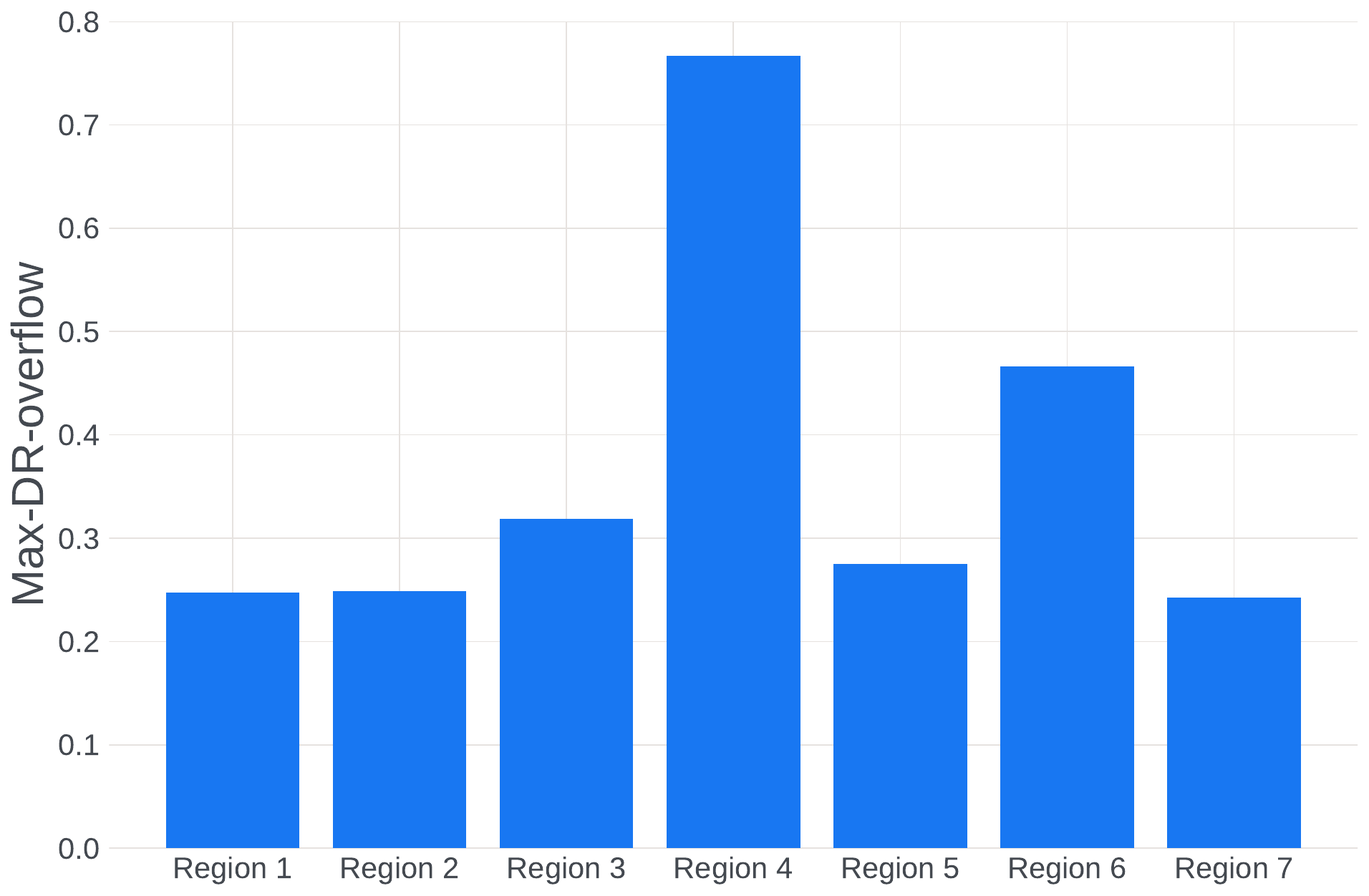}
    \caption{Before adjustment.} 
    \label{fig:DRPrimaryBalanceBefore}
\end{subfigure}%
\begin{subfigure}{.48\columnwidth}
  \centering
    \includegraphics[keepaspectratio,width=\columnwidth]{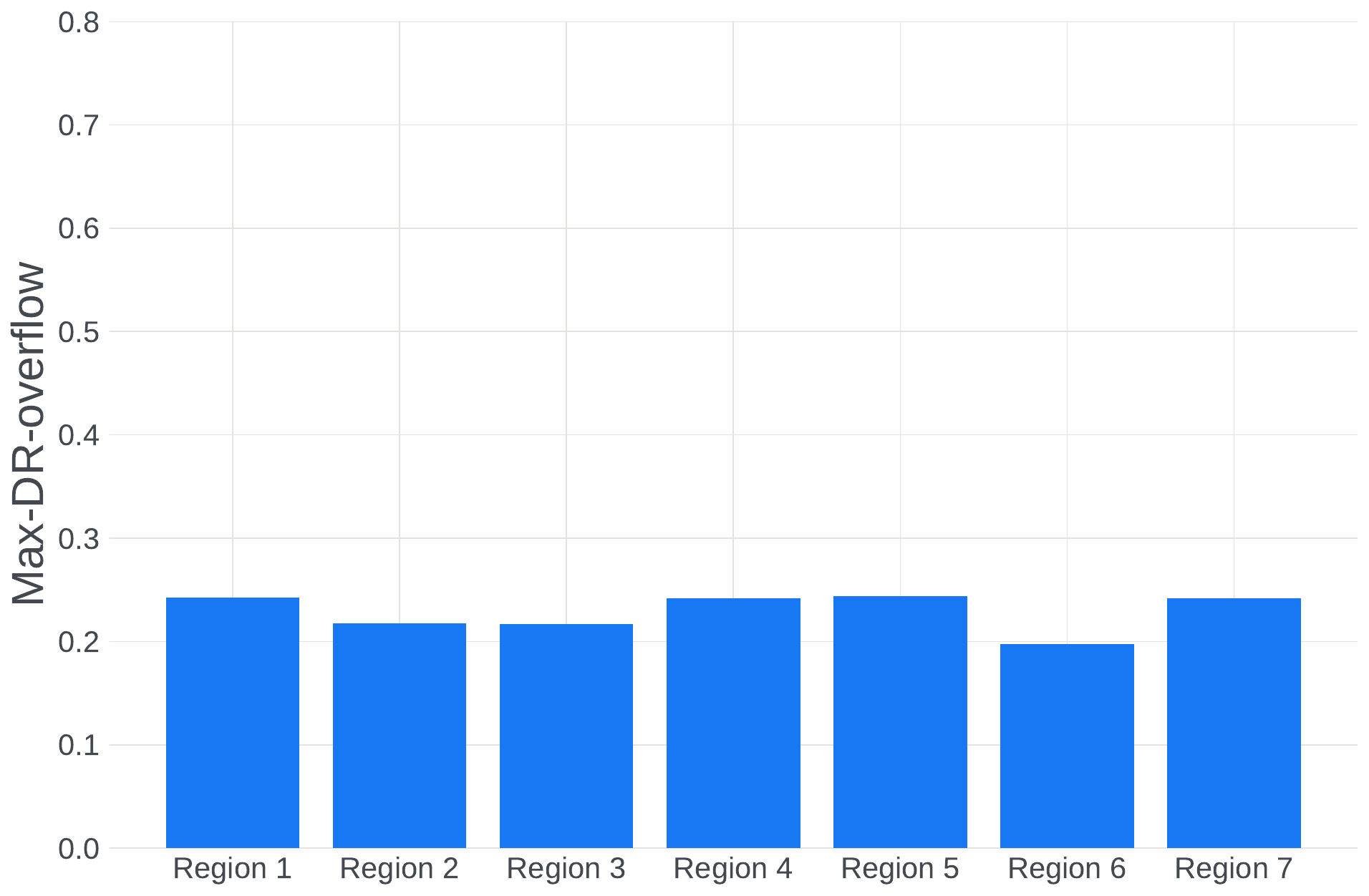}
    \caption{After adjustment.} 
    \label{fig:DRPrimaryBalanceAfter}
\end{subfigure}
\caption{\sys adjusts fallback regions for primaries to achieve a balanced max-DR-overflow distribution among healthy regions.}
\label{fig:DRPrimaryBalance}
\end{figure}

In October 2024, the MySQL.udb operator adjusted its global capacity allocation. Consequently, after a potential regional failure and the redistribution of primaries in that region, some regions would experience an unbalanced load due to hosting a disproportionate number of primaries.

We define the \emph{DR-overflow} metric for region $X$ as the fraction of $X$’s total capacity consumed by new primaries relocated from region $Y$ when $Y$ fails. With $n$ regions, there are $n-1$ disaster scenarios where a region other than $X$ fails. We calculate the maximum DR-overflow across these scenarios, referred to as region $X$'s \emph{max-DR-overflow}. \cref{fig:DRPrimaryBalanceBefore} shows the max-DR-overflow across regions, ranging from $0.24$ to $0.76$, indicating an unbalanced load during DR events.

To address this imbalance, \sys computed a new DR plan that rebalanced fallback regions for primaries. The updated plan significantly improved load distribution, as shown in \cref{fig:DRPrimaryBalanceAfter}, with the max-DR-overflow narrowing to a range of $0.19$ to $0.24$. This underscores the critical need to continuously update DR plans in response to changes.

\subsection{Hardware Selection} \label{SS:EVAL:hardware}

Traditional hardware selection benchmarks a service against hardware options, chooses the most cost-effective one, and maintains that choice until better hardware becomes available. Reverting to older hardware is rare. In contrast, GSP optimizes total cost-effectiveness across multiple tenants, not just individual ones, and may use older hardware when beneficial. For example, if ML Model A uses H100 GPUs and a new Model B is launched that utilizes H100 more efficiently, GSP may migrate Model A to A100 GPUs to free H100 for Model B. 

We demonstrate how GSP jointly optimizes service placement and hardware selection using a model that utilizes approximately 1,700 GPUs across 17 regions. \cref{fig:ipnext-HH-Flex} illustrates the model's A100 and H100 usage in two regions: Region 1 in Europe and Region 2 on the U.S. West Coast. GPU usage varied significantly over time. For instance, in Region 1, A100 usage fluctuated between 100 and 200 GPUs over three days. Around the 27th hour, \sys added both A100 and H100 GPUs in Region 2 to address rising demand. Between hours 30 and 40, \sys significantly increased A100 usage in Region 1 while reducing both A100 and H100 usage in Region 2, freeing GPUs in Region 2 for others. Overall, this example demonstrates that GSP optimizes resource allocation holistically by: (1) optimizing a model to use a mix of heterogeneous GPUs, (2) coordinating GPU allocation across regions, models, and GPU types, and (3) increasing the usage of older hardware for one model to free up newer hardware for others.

\begin{figure}[t!] 
    \centering
    \includegraphics[keepaspectratio,width=\figshrink\columnwidth]{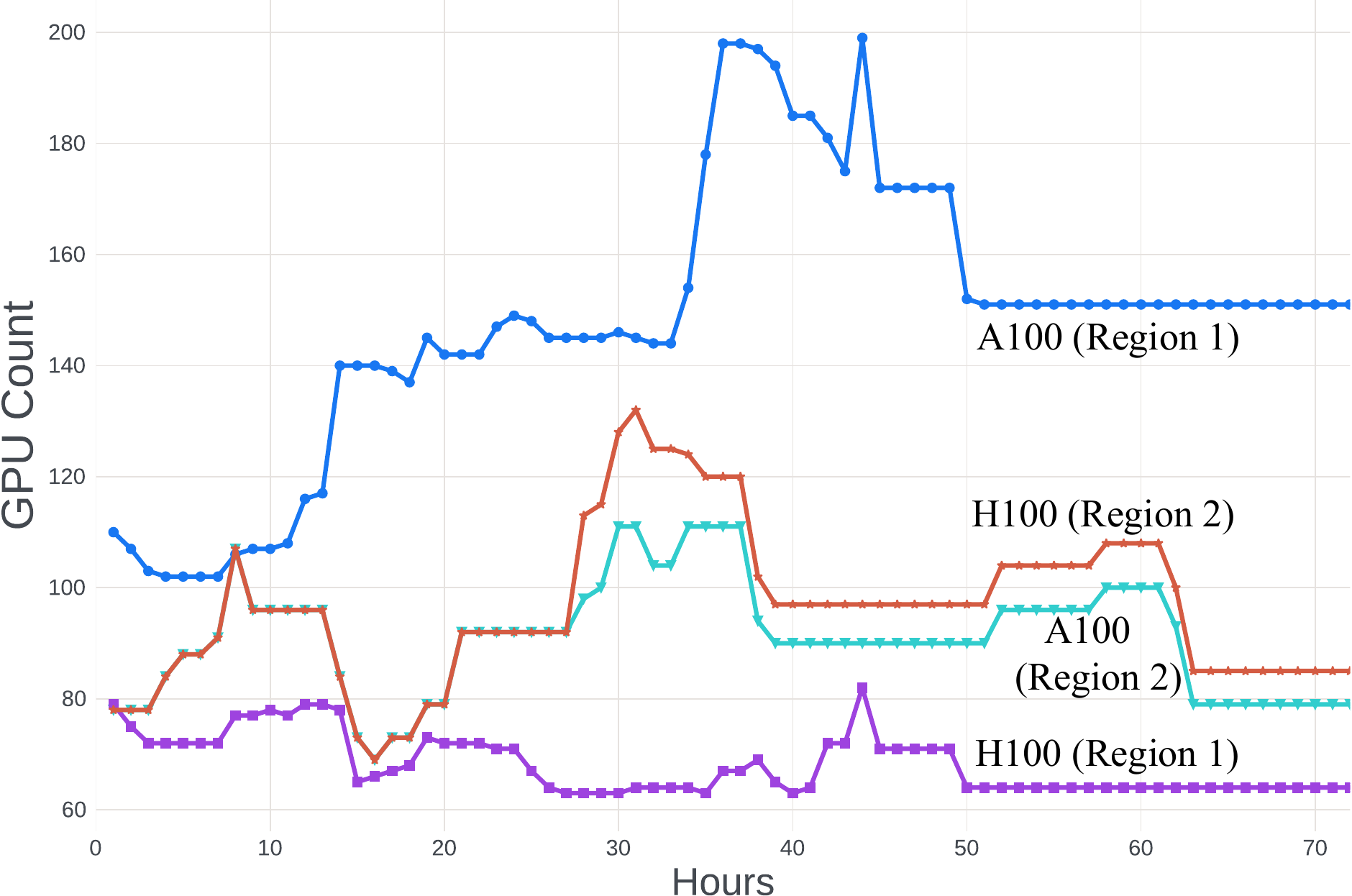}
    \caption{An ML model's usage of A100 and H100 GPUs. }
    \label{fig:ipnext-HH-Flex}
\end{figure}

\subsection{GSP Scalability} \label{SS:EVAL:PerfScale}

\begin{table}[] 

\centering
\resizebox{0.95\columnwidth}{!}{%
\begin{tabular}{|c|r|rrr|r|}
\hline
\multirow{2}{*}{\textbf{Domain}} &
  \multicolumn{1}{c|}{\multirow{2}{*}{\textbf{Tenants}}} &
  \multicolumn{3}{c|}{\textbf{Runtime in Minutes (P99)}} &
  \multicolumn{1}{c|}{\multirow{2}{*}{\begin{tabular}[c]{@{}c@{}}\textbf{Solver Move} \\ \textbf{Evaluation (P99)} \end{tabular}}} \\ \cline{3-5}
 &
  \multicolumn{1}{c|}{} &
  \multicolumn{1}{c|}{Fetch} &
  \multicolumn{1}{c|}{Formulate} &
  \multicolumn{1}{c|}{Solve} &
  \multicolumn{1}{c|}{} \\ \hline
\IPNextNS.ads     & O(1000)   & \multicolumn{1}{r|}{0.74}   & \multicolumn{1}{r|}{0.02} & 0.14   & 579   \\ \hline
\IPNextNS.ip      & O(10,000)   & \multicolumn{1}{r|}{0.61}   & \multicolumn{1}{r|}{1.41} & 2.30   & 5978  \\ \hline
MySQL.udb      & O(100,000) & \multicolumn{1}{r|}{0.67}  & \multicolumn{1}{r|}{0.36} & 246.99 & 58614 \\ \hline
MySQL.msg      & O(10,000)   & \multicolumn{1}{r|}{0.16}  & \multicolumn{1}{r|}{0.02} & 5.10   & 1700  \\ \hline
\LaserNS.flash    & O(10,000)  & \multicolumn{1}{r|}{0.7} & \multicolumn{1}{r|}{4.79} & 123.07 & 240   \\ \hline
\LaserNS.ram      & O(1,000)    & \multicolumn{1}{r|}{3.76}  & \multicolumn{1}{r|}{0.06} & 0.72   & 1544  \\ \hline
\LaserNS.realtime & O(1,000)  & \multicolumn{1}{r|}{4.09}  & \multicolumn{1}{r|}{0.10} & 1.09   & 30    \\ \hline
\GalileoNS.flash  & O(1,000)  & \multicolumn{1}{r|}{11.83} & \multicolumn{1}{r|}{0.60} & 16.92  & 1716  \\ \hline
\end{tabular}%
}
\caption{Execution time of GSP.}
\vspace{-2em}
\label{tab:GSPPerf}
\end{table}

While GSP produces high-quality optimization outcomes, it needs to scale in order to manage a large cloud. \cref{tab:GSPPerf} shows the execution time of GSP for different services, broken down into three stages: 1) Fetch, where GSP collects input data; 2) Formulate, where GSP formulates an assignment problem to model service placement; and 3) Solve, where GSP uses the \rebalancer to compute the deployment plans.

The runtime variation across domains is generally attributed to differences in their scales and complexities. Another factor is that some optimizations (e.g., reducing state fetch time) have been rolled out only to the domains that need them most urgently. We will enable them more widely.

The Solve stage is the most time-consuming, as an effective deployment change improves optimization objectives, reduces constraint violations, or both. To identify such effective changes, the \rebalancer simulates many potential changes, most of which are ineffective, retaining only the effective ones. These simulated potential changes, called ``move evaluations,'' are shown in the last column of the table. The execution time positively correlates with the number of move evaluations. In general, when capacity is tight, more move options are evaluated to identify an effective one.

MySQL.udb, with nearly 200,000 tenants, has the longest solve time at around four hours. To reduce this, the problem can be partitioned into smaller sub-problems, such as splitting the tenants into two pools of 100,000, trading off solve time against potential load imbalance. However, partitioning has not been necessary for MySQL.udb due to its high replication factor, which absorbs short-term workload fluctuations without immediate placement adjustments. In contrast, \IPNextNS, which uses expensive GPUs for ML inference and frequently launches new models, requires more precise resource allocation and faster solve times. We are monitoring scale forecasts and have a suite of optimization ideas ready for when the need arises.

\section{Lessons Learned and Discussion}

\subsection{Production Incidents}

Our company categorizes the severity of production incidents from SEV0 (most severe) to SEV4 (least severe). SEV3 and SEV4 are minor incidents. Over GSP's three-year lifespan, it experienced zero SEV0, one SEV1, and one SEV2. We describe the SEV1 and SEV2 incidents below.

\paragraph{Automation malfunctions (SEV1).}
Our ML engineers constantly create new derivative models—known as Quick-Experimentation (QE) models—based on production models to explore better model architectures. While both QE and production models receive production traffic for A/B testing,  most traffic goes to production models. In the SEV1 incident, some production models were mistakenly treated as QE models due to a sequence of mistakes, denoted as $\mathcal{M}_i$ below.

Initially, a QE model was configured to test a new GSP feature in a staging environment, but it was mistakenly deployed to the production environment (\emph{mistake} $\mathcal{M}_1$). The test was intended to affect only this QE model, but it inadvertently affected some production models ($\mathcal{M}_2$). GSP uses different algorithms with distinct optimization goals and constraints: the algorithm for production models sizes capacity based on user traffic, while the algorithm for QE models sizes capacity based on certain guarantees instead of traffic, as QE models may receive little traffic. The mistaken test caused the optimization algorithm for QE models to be applied to some production models ($\mathcal{M}_3$), ignoring their high production traffic and reducing their aggregate capacity to only 11\% of the original value.

GSP's two safety mechanisms should have prevented this incident. First, the throttling mechanism limits capacity downsizing to no more than 5\% per placement plan, but this only applies to production models. Since some production models were mistakenly treated as QE models, the throttling mechanism was bypassed ($\mathcal{M}_4$). Second, the destructive-change protection (DCP) mechanism holistically validates new placement plans to prevent drastic changes. However, DCP has different code paths for different validations. It executed the wrong path in this case, hence not catching the issue ($\mathcal{M}_5$). This incorrect code path selection was caused by an unintended code change made several months prior to the incident.

This incident highlights the complexity of production environments and reinforces a crucial lesson learned from numerous large-scale production incidents: such events typically occur when several mistakes ($\mathcal{M}_1$--$\mathcal{M}_5$)
coincide and defeat even defense in depth. To mitigate this risk, it is essential to develop comprehensive test cases and regularly conduct fire drill exercises to validate these defensive mechanisms.

\paragraph{No placement plan (SEV2).} Due to space constraints, we summarize the SEV2 incident: GSP failed to generate a placement plan for a model because of a bug in its optimization constraints, which manifests only when GPU capacity is extremely tight.

\ignore{GSP autoscales a Llama4 model by updating its placement plan every five minutes, adapting to changing user traffic. During peak hours after a product launch, GPU capacity became extremely tight—99\% of H100 and nearly 100\% of H200 were already allocated. As traffic surged, GSP tried to add 80 containers but fell short by three in one region. Although these three containers were available globally and could have been placed manually, a latent bug in GSP—triggered only under extreme capacity constraints—caused a partial placement plan that was short by three containers. Adding the remaining 77 containers would have mostly met demand, but GSP does not execute partial plans due to safety concerns---balancing theoretic safety and practical resilience is an area for future research.

Without effective autoscaling, the model experienced a 9\% error rate on user requests. To mitigate this, we disabled GSP's placement automation for the model and manually upsized its jobs. This example shows that treating GSP as an optional optimization—and allowing manual overrides—improves system resilience during unexpected events.

This example highlights GSP's ability to autoscale globally across regions, unlike public cloud autoscaling, which is limited to isolated regions. The option to override GSP with manual intervention also enhances cloud resilience during unexpected events.}

\subsection{Ineffectiveness of the FederatedJob Abstraction} 
Federating a service across multiple clusters (i.e., regions) naturally motivates the need for a \emph{FederatedJob} abstraction. This abstraction preserves backward compatibility with the cluster manager’s single-job interface while transparently representing and managing the service’s multiple jobs across clusters. For example, users who previously updated tasks in a single-cluster job with a specific command can now use the same command to update a FederatedJob. Internally, the FederatedJob propagates the update to all tasks across the service’s multiple jobs, effectively abstracting away the complexity of managing jobs in multiple clusters.

In open source, the Kubernetes Federation project~\cite{k8s-federation} attempted to introduce the FederatedJob abstraction but ultimately failed. Similarly, within our cloud, we spent years developing our own FederatedJob abstraction. While it remains in active use, its adoption has been limited, and it is primarily applied in niche scenarios—such as masking region identities to simplify the process of bootstrapping new regions. These limitations arise from the inherent fragility of the FederatedJob abstraction and the impracticality of achieving full compatibility with the single-job interface.

Our experience suggests that managing a service’s jobs across multiple regions is more effective when using higher-level abstractions, rather than attempting to mimic the cluster manager's interface for multiple jobs. For instance, Conveyor~\cite{grubic_conveyor_2023} interacts with individual cluster managers to update a service's software globally and enable continuous software deployment, while GSP seamlessly manages global resource allocation without attempting to completely obscure the fact that users are interacting with multiple regions.

\subsection{Applicability to Public Clouds}
Although GSP was originally designed for our private cloud, we believe its core concepts can be adapted to public clouds. Large customers in public clouds (e.g., Netflix and Snapchat) often reserve significant capacity across multiple regions and operate their own Virtual Private Clouds (VPCs) within this reserved capacity. In these VPCs, each customer can implement a GSP-like solution to manage their resources. Some adaptation is necessary; for example, the VPC equivalent of GSP’s Machine Allocator would need to allocate virtual machines rather than physical ones.

In addition to the VPC solution above, which requires each large customer to implement GSP independently, public clouds could also offer a GSP-like solution as a shared, extensible framework for their customers. This framework would expose APIs for integration—for example, enabling customers to supply traffic data to GSP and execute routing plans generated by GSP. Furthermore, GSP's extensible architecture—with pluggable domain backends (\cref{fig:GSP-WORKFLOW})—is well-suited to this model. This architecture was originally designed to accommodate a wide range of legacy services at our company, each with drastically different requirements, much like the diverse needs of cloud customers. Such extensible frameworks are not foreign to public clouds; for example, AWS Auto Scaling and Elastic Load Balancing already support custom metrics and policies.

\section{Related Work} \label{SEC:related}

\paragraph{Geo-distributed service placement.} As a pioneer in this area, Volley \cite{agarwal_volley_2010} employs an iterative, greedy algorithm to determine data placement across regions based on user access logs. However, it has several limitations relative to the requirements of generic service placement, such as assuming a fixed replica count and not considering disaster readiness, hardware selection, or traffic routing. Many follow-up works after Volley have similar limitations~\cite{aral2018decentralized, endo2011resource, farhadi2021service, hedhli2021survey, kaur2019data, ning2020distributed, taleb2016follow, yang2015cost, annamalai2018sharding, ardekani2014self, uluyol2020near, wu2013spanstore, xu2013joint}. 

\paragraph{Federation.} \scode{Mck8s} \cite{tamiru_mck8s_2021} and \scode{ge-kube} \cite{rossi_elastic_2019,rossi_geo-distributed_2020} extend Kubernetes Federation~\cite{k8s-federation} to factor in latency and capacity when selecting regions. Their greedy algorithms focus on one placement aspect at a time and do not account for disaster readiness. Sky computing~\cite{stoica2021cloud} advocates for federation and interoperability across cloud vendors, whereas GSP focuses on abstracting away regions within a single cloud provider. In addition, GSP tackles service placement, latency optimization, global routing, disaster preparedness, and hardware selection—areas not fully addressed by Sky computing.

\paragraph{Autoscaling.} Autoscaling~\cite{rzadca-autpilot, aws-autoscaling} adjusts replica counts based on observed traffic within an availability zone or region. It makes local decisions and does not consider multiple tenants or global placement subject to latency SLOs.

\ignore{
spanstore: 
considers PUT/GET seperatly
handles quorum /locking/ consistency 
}

\paragraph{Geo-distributed databases and storage.} 
SPANStore \cite{wu_spanstore_2013} explored latency-aware geo-replication of key-value stores across multiple public clouds, while Tuba \cite{ardekani_self-configurable_2014} leverages Pileus~\cite{terry_consistency-based_2013} to deliver a similar offering on top of Microsoft's Azure. Both focus on minimizing read and write latency independently, for strong and eventual consistency stores, while also proposing a reactive disaster-recovery feature. Unlike SPANStore, Tuba, and others \cite{li2012making}, our approach considers capacity constraints and proactively prepares for disasters. PANDO \cite{uluyol_near-optimal_2020} suggests dynamic quorums and delegate assignment as latency-aware optimizations to avoid high-latency communication links, which complements \sys.

\paragraph{Demand prediction.} \scode{Ge-kube} uses reinforcement learning for predicting demand and deciding replica count. Bashir et al.~\cite{bashir_take_2021} adopt over-commitment policies aimed at achieving the highest predicted utilization. Amiri and Mohammad-Khanli provide a survey on demand prediction~\cite{amiri2017survey}. We consider demand prediction to be complementary to our work, as \sys can adopt various demand prediction policies.

\paragraph{Model serving.} Nexus~\cite{shen_nexus_2019} enables application-wide multi-model serving by leveraging squishy bin packing for optimal GPU sharing. INFAAS~\cite{romero_infaas_2021} and CLOCKWORK~\cite{gujarati_serving_2020} prioritize stable response times in model serving. While these approaches and others~\cite{ma_pps_2024,mendoza_interference-aware_2021} focus on specific aspects of model serving, they do not address the broader service deployment challenges that \sys aims to solve.

\paragraph{Adjacent problem domains.} Multiple studies~\cite{viswanathan_clarinet_nodate,li_fault-tolerant_2022,oh_network_2022,bergui_survey_2021,you_ship_2021} optimize data-science-like tasks by considering trade-offs between local compute and transfer costs. Pipelines for ML model training~\cite{choudhury_mast_2024} share similar problem characteristics. These tasks can leverage static and predictable data locations and compute operations for such optimizations, whereas \sys must adapt to continuously shifting demands and capacity. Salaht et al.\ \cite{salaht_overview_2020} survey placement strategies for fog and edge computing, addressing additional challenges posed by client and fog node mobility.

\section{Conclusion}

We presented our vision for transforming the cloud into an autonomous, planet-scale computer without regional boundaries. In this vision, \sys is the central orchestrator that optimizes service placement, while meeting  SLOs, reducing hardware usage, and improving service quality. 
Although GSP currently manages diverse services across half a million servers, we are still in the early stages of fully realizing this ambitious vision. We hope our experience will inspire the community to collectively pursue its full potential.

\bibliographystyle{plain}
\bibliography{Yaniv_AutoExport_Systems,more,extra_systems}

\begin{thebibliography}{10}

\bibitem{load-test-comparison}
Rabiya Abbas, Zainab Sultan, and Shahid~Nazir Bhatti.
\newblock Comparative analysis of automated load testing tools: Apache jmeter,
  microsoft visual studio (tfs), loadrunner, siege.
\newblock In {\em 2017 international conference on communication technologies
  (comtech)}, pages 39--44. IEEE, 2017.

\bibitem{slicer}
Atul Adya, Daniel Myers, Jon Howell, Jeremy Elson, Colin Meek, Vishesh Khemani,
  Stefan Fulger, Pan Gu, Lakshminath Bhuvanagiri, Jason Hunter, et~al.
\newblock Slicer: Auto-sharding for datacenter applications.
\newblock In {\em 12th {USENIX} Symposium on Operating Systems Design and
  Implementation ({OSDI})}, pages 739--753, 2016.

\bibitem{agarwal_volley_2010}
Sharad Agarwal, John Dunagan, Navendu Jain, Stefan Saroiu, Alec Wolman, and
  Harbinder Bhogan.
\newblock Volley: Automated data placement for \{Geo-Distributed\} cloud
  services.
\newblock In {\em {NSDI} '10}, 2010.

\bibitem{amiri2017survey}
Maryam Amiri and Leyli Mohammad-Khanli.
\newblock Survey on prediction models of applications for resources
  provisioning in cloud.
\newblock {\em Journal of Network and Computer Applications}, 82:93--113, 2017.

\bibitem{annamalai2018sharding}
Muthukaruppan Annamalai, Kaushik Ravichandran, Harish Srinivas, Igor Zinkovsky,
  Luning Pan, Tony Savor, David Nagle, and Michael Stumm.
\newblock Sharding the shards: managing datastore locality at scale with akkio.
\newblock In {\em 13th USENIX Symposium on Operating Systems Design and
  Implementation (OSDI 18)}, pages 445--460, 2018.

\bibitem{aral2018decentralized}
Atakan Aral and Tolga Ovatman.
\newblock A decentralized replica placement algorithm for edge computing.
\newblock {\em IEEE transactions on network and service management},
  15(2):516--529, 2018.

\bibitem{ardekani_self-configurable_2014}
Masoud~Saeida Ardekani and D.~Terry.
\newblock A self-configurable geo-replicated cloud storage system.
\newblock In {\em {OSDI} '14}, 2014.

\bibitem{ardekani2014self}
Masoud~Saeida Ardekani and Douglas~B Terry.
\newblock {A Self-Configurable Geo-Replicated Cloud Storage System}.
\newblock In {\em 11th USENIX Symposium on Operating Systems Design and
  Implementation (OSDI 14)}, pages 367--381, 2014.

\bibitem{aws-autoscaling}
AWS.
\newblock Aws auto scaling, 2024.

\bibitem{cloud-hardware-variance}
{Variation in the availability of Amazon EC2 instance types across regions},
  2024.
\newblock
  \url{https://docs.aws.amazon.com/ec2/latest/instancetypes/ec2-instance-regions.html}.

\bibitem{bashir_take_2021}
Noman Bashir, Nan Deng, Krzysztof Rzadca, David Irwin, Sree Kodak, and Rohit
  Jnagal.
\newblock Take it to the limit: peak prediction-driven resource overcommitment
  in datacenters.
\newblock In {\em Proceedings of the Sixteenth European Conference on Computer
  Systems}, {EuroSys} '21, pages 556--573. Association for Computing Machinery,
  2021.

\bibitem{bergui_survey_2021}
Mohammed Bergui, Said Najah, and Nikola~S Nikolov.
\newblock A survey on bandwidth-aware geo-distributed frameworks for big-data
  analytics.
\newblock {\em Journal of Big Data}, 8(1):40, 2021.

\bibitem{choudhury_mast_2024}
Arnab Choudhury, Yang Wang, Tuomas Pelkonen, Kutta Srinivasan, Abha Jain,
  Shenghao Lin, Delia David, Siavash Soleimanifard, Michael Chen, Abhishek
  Yadav, Ritesh Tijoriwala, Denis Samoylov, and Chunqiang Tang.
\newblock \{{MAST}\}: Global scheduling of \{{ML}\} training across
  \{Geo-Distributed\} datacenters at hyperscale.
\newblock In {\em 18th USENIX Symposium on Operating Systems Design and
  Implementation (OSDI 24)}, pages 563--580, 2024.

\bibitem{servicelab}
Mike Chow, Yang Wang, William Wang, Ayichew Hailu, Rohan Bopardikar, Bin Zhang,
  Jialiang Qu, David Meisner, Santosh Sonawane, Yunqi Zhang, Rodrigo Paim, Mack
  Ward, Ivor Huang, Matt McNally, Daniel Hodges, Zoltan Farkas, Caner Gocmen,
  Elvis Huang, and Chunqiang Tang.
\newblock {ServiceLab: Preventing Tiny Performance Regressions at Hyperscale
  through Pre-Production Testing}.
\newblock In {\em Proceedings of the 28th Symposium on Operating Systems
  Principles}, 2024.

\bibitem{hydra}
Carlo Curino, Subru Krishnan, Konstantinos Karanasos, Sriram Rao, Giovanni~M.
  Fumarola, Botong Huang, Kishore Chaliparambil, Arun Suresh, Young Chen, Solom
  Heddaya, Roni Burd, Sarvesh Sakalanaga, Chris Douglas, Bill Ramsey, and Raghu
  Ramakrishnan.
\newblock Hydra: a federated resource manager for data-center scale analytics.
\newblock In {\em 16th USENIX Symposium on Networked Systems Design and
  Implementation (NSDI 19)}, pages 177--192, Boston, MA, February 2019. USENIX
  Association.

\bibitem{endo2011resource}
Patricia~Takako Endo, Andre~Vitor de~Almeida~Palhares, Nadilma~Nunes Pereira,
  Glauco~Estacio Goncalves, Djamel Sadok, Judith Kelner, Bob Melander, and
  Jan-Erik Mangs.
\newblock Resource allocation for distributed cloud: concepts and research
  challenges.
\newblock {\em IEEE network}, 25(4):42--46, 2011.

\bibitem{flux}
Marius Eriksen, Kaushik Veeraraghavan, Yusuf Abdulghani, Andrew Birchall,
  Po-Yen Chou, Richard Cornew, Adela Kabiljo, Ranjith~Kumar S, Maroo Lieuw,
  Justin Meza, Scott Michelson, Thomas Rohloff, Hayley Russell, Jeff Qin, and
  Chunqiang Tang.
\newblock {Global Capacity Management with Flux}.
\newblock In {\em Proceedings of the {17th {USENIX} Symposium on Operating
  Systems Design and Implementation}}, 2023.

\bibitem{farhadi2021service}
Vajiheh Farhadi, Fidan Mehmeti, Ting He, Thomas~F La~Porta, Hana Khamfroush,
  Shiqiang Wang, Kevin~S Chan, and Konstantinos Poularakis.
\newblock Service placement and request scheduling for data-intensive
  applications in edge clouds.
\newblock {\em IEEE/ACM Transactions on Networking}, 29(2):779--792, 2021.

\bibitem{grubic_conveyor_2023}
Boris Grubic, Yang Wang, Tyler Petrochko, Ran Yaniv, Brad Jones, David Callies,
  Matt Clarke-Lauer, Dan Kelley, Soteris Demetriou, Kenny Yu, and Chunqiang
  Tang.
\newblock Conveyor: \{One-Tool-Fits-All\} continuous software deployment at
  meta.
\newblock pages 325--342.

\bibitem{gujarati_serving_2020}
Arpan Gujarati and Reza Karimi.
\newblock Serving {DNNs} like clockwork: Performance predictability from the
  bottom up.
\newblock In {\em {OSDI} '20}, 2020.

\bibitem{hedhli2021survey}
Ameni Hedhli and Haithem Mezni.
\newblock A survey of service placement in cloud environments.
\newblock {\em Journal of Grid Computing}, 19(3):23, 2021.

\bibitem{yugong}
Yuzhen Huang, Yingjie Shi, Zheng Zhong, Yihui Feng, James Cheng, Jiwei Li,
  Haochuan Fan, Chao Li, Tao Guan, and Jingren Zhou.
\newblock {Yugong: Geo-Distributed Data and Job Placement at Scale}.
\newblock {\em Proc. VLDB Endow.}, 12(12):2155–2169, aug 2019.

\bibitem{kaur2019data}
Avinash Kaur, Pooja Gupta, Manpreet Singh, and Anand Nayyar.
\newblock Data placement in era of cloud computing: a survey, taxonomy and open
  research issues.
\newblock {\em Scalable Computing: Practice and Experience}, 20(2):377--398,
  2019.

\bibitem{k8s-federation}
{Kubernetes Federation}, 2025.
\newblock
  {\url{https://github.com/kubernetes/community/tree/master/sig-multicluster}}.

\bibitem{rebalancer}
Neeraj Kumar, Pol~Mauri Ruiz, Vijay Menon, Igor Kabiljo, Mayank Pundir, Andrew
  Newell, Daniel Lee, Liyuan Wang, and Chunqiang Tang.
\newblock {Optimizing Resource Allocation in Hyperscale Datacenters:
  Scalability, Usability, and Experiences}.
\newblock In {\em 18th USENIX Symposium on Operating Systems Design and
  Implementation (OSDI 24)}, 2024.

\bibitem{shardmanager}
Sangmin Lee, Zhenhua Guo, Omer Sunercan, Jun Ying, Thawan Kooburat, Suryadeep
  Biswal, Jun Chen, Kun Huang, Yatpang Cheung, Yiding Zhou, Kaushik
  Veeraraghavan, Biren Damani, Pol~Mauri Ruiz, Vikas Mehta, and Chunqiang Tang.
\newblock {Shard Manager: A Generic Shard Management Framework for
  Geo-Distributed Applications}.
\newblock In {\em Proceedings of the ACM SIGOPS 28th Symposium on Operating
  Systems Principles}, SOSP '21, page 553–569, 2021.

\bibitem{li2012making}
Cheng Li, Daniel Porto, Allen Clement, Johannes Gehrke, Nuno Pregui{\c{c}}a,
  and Rodrigo Rodrigues.
\newblock Making $\{$Geo-Replicated$\}$ systems fast as possible, consistent
  when necessary.
\newblock In {\em 10th USENIX Symposium on Operating Systems Design and
  Implementation (OSDI 12)}, pages 265--278, 2012.

\bibitem{li_fault-tolerant_2022}
Chunlin Li, Jun Liu, Min Wang, and Youlong Luo.
\newblock Fault-tolerant scheduling and data placement for scientific workflow
  processing in geo-distributed clouds.
\newblock {\em Journal of Systems and Software}, 187:111227, 2022.

\bibitem{ma_pps_2024}
Kaihao Ma, Zhenkun Cai, Xiao Yan, Yang Zhang, Zhi Liu, Yihui Feng, Chao Li, Wei
  Lin, and James Cheng.
\newblock Pps: Fair and efficient black-box scheduling for multi-tenant gpu
  clusters.
\newblock {\em Parallel Computing}, 120:103082, 2024.

\bibitem{mendoza_interference-aware_2021}
Daniel Mendoza, Francisco Romero, Qian Li, Neeraja~J. Yadwadkar, and Christos
  Kozyrakis.
\newblock Interference-aware scheduling for inference serving.
\newblock In {\em Proceedings of the 1st Workshop on Machine Learning and
  Systems}, {EuroMLSys} '21, pages 80--88. Association for Computing Machinery,
  2021.

\bibitem{ras}
Andrew Newell, Dimitrios Skarlatos, Jingyuan Fan, Pavan Kumar, Maxim
  Khutornenko, Mayank Pundir, Yirui Zhang, Mingjun Zhang, Yuanlai Liu, Linh Le,
  Brendon Daugherty, Apurva Samudra, Prashasti Baid, James Kneeland, Igor
  Kabiljo, Dmitry Shchukin, Andre Rodrigues, Scott Michelson, Ben Christensen,
  Kaushik Veeraraghavan, and Chunqiang Tang.
\newblock {RAS: Continuously Optimized Region-Wide Datacenter Resource
  Allocation}.
\newblock In {\em {Proceedings of the 28th ACM Symposium on Operating Systems
  Principles}}, 2021.

\bibitem{ning2020distributed}
Zhaolong Ning, Peiran Dong, Xiaojie Wang, Shupeng Wang, Xiping Hu, Song Guo,
  Tie Qiu, Bin Hu, and Ricky~YK Kwok.
\newblock Distributed and dynamic service placement in pervasive edge computing
  networks.
\newblock {\em IEEE Transactions on Parallel and Distributed Systems},
  32(6):1277--1292, 2020.

\bibitem{oh_network_2022}
Kwangsung Oh, Minmin Zhang, Abhishek Chandra, and Jon Weissman.
\newblock Network cost-aware geo-distributed data analytics system.
\newblock {\em IEEE Transactions on Parallel and Distributed Systems},
  33(6):1407--1420, 2022.
\newblock Conference Name: {IEEE} Transactions on Parallel and Distributed
  Systems.

\bibitem{romero_infaas_2021}
Francisco Romero, Qian Li, N.~Yadwadkar, and Christos Kozyrakis.
\newblock {INFaaS}: Automated model-less inference serving.
\newblock In {\em 2021 USENIX Annual Technical Conference (USENIX ATC 21)},
  2021.

\bibitem{rossi_elastic_2019}
Fabiana Rossi, Valeria Cardellini, and Francesco~Lo Presti.
\newblock Elastic deployment of software containers in geo-distributed
  computing environments.
\newblock In {\em 2019 {IEEE} Symposium on Computers and Communications
  ({ISCC})}, pages 1--7, 2019.
\newblock {ISSN}: 2642-7389.

\bibitem{rossi_geo-distributed_2020}
Fabiana Rossi, Valeria Cardellini, Francesco~Lo Presti, and Matteo Nardelli.
\newblock Geo-distributed efficient deployment of containers with kubernetes.
\newblock {\em Computer Communications}, 159:161--174, 2020.

\bibitem{rzadca-autpilot}
Krzysztof Rzadca, Paweł Findeisen, Jacek Świderski, Przemyslaw Zych,
  Przemyslaw Broniek, Jarek Kusmierek, Paweł~Krzysztof Nowak, Beata Strack,
  Piotr Witusowski, Steven Hand, and John Wilkes.
\newblock Autopilot: Workload autoscaling at google scale.
\newblock In {\em Proceedings of the Fifteenth European Conference on Computer
  Systems}, 2020.

\bibitem{salaht_overview_2020}
Farah~Ait Salaht, Fr{\'e}d{\'e}ric Desprez, and Adrien Lebre.
\newblock An overview of service placement problem in fog and edge computing.
\newblock {\em ACM Computing Surveys (CSUR)}, 53(3):1--35, 2020.

\bibitem{servicerouter}
Harshit Saokar, Soteris Demetriou, Nick Magerko, Max Kontorovich, Josh
  Kirstein, Margot Leibold, Dimitrios Skarlatos, Hitesh Khandelwal, and
  Chunqiang Tang.
\newblock {ServiceRouter: a Scalable and Minimal Cost Service Mesh}.
\newblock In {\em Proceedings of the {17th {USENIX} Symposium on Operating
  Systems Design and Implementation}}, 2023.

\bibitem{shen_nexus_2019}
Haichen Shen, Lequn Chen, Yuchen Jin, Liangyu Zhao, Bingyu Kong, Matthai
  Philipose, A.~Krishnamurthy, and Ravi Sundaram.
\newblock Nexus: a {GPU} cluster engine for accelerating {DNN}-based video
  analysis.
\newblock In {\em Proceedings of the 27th {ACM} Symposium on Operating Systems
  Principles}, volume null, 2019.

\bibitem{stoica2021cloud}
Ion Stoica and Scott Shenker.
\newblock From cloud computing to sky computing.
\newblock In {\em Proceedings of the Workshop on Hot Topics in Operating
  Systems}, pages 26--32, 2021.

\bibitem{taleb2016follow}
Tarik Taleb, Adlen Ksentini, and Pantelis~A Frangoudis.
\newblock Follow-me cloud: When cloud services follow mobile users.
\newblock {\em IEEE Transactions on Cloud Computing}, 7(2):369--382, 2016.

\bibitem{tamiru_mck8s_2021}
Mulugeta~Ayalew Tamiru, Guillaume Pierre, Johan Tordsson, and Erik Elmroth.
\newblock mck8s: An orchestration platform for geo-distributed multi-cluster
  environments.
\newblock In {\em 2021 International Conference on Computer Communications and
  Networks ({ICCCN})}, pages 1--10, 2021.
\newblock {ISSN}: 2637-9430.

\bibitem{twine}
Chunqiang Tang, Kenny Yu, Kaushik Veeraraghavan, Jonathan Kaldor, Scott
  Michelson, Thawan Kooburat, Aravind Anbudurai, Matt Clark, Kabir Gogia, Long
  Cheng, Ben Christensen, Alex Gartrell, Maxim Khutornenko, Sachin Kulkarni,
  Marcin Pawlowski, Tuomas Pelkonen, Andre Rodrigues, Rounak Tibrewal,
  Vaishnavi Venkatesan, , and Peter Zhang.
\newblock Twine: A unified cluster management system for shared infrastructure.
\newblock In {\em 14th USENIX Symposium on Operating Systems Design and
  Implementation (OSDI 20)}, pages 787--803, 2020.

\bibitem{tang_twine_2020}
Chunqiang Tang, Kenny Yu, Kaushik Veeraraghavan, Jonathan Kaldor, Scott
  Michelson, Thawan Kooburat, Aravind Anbudurai, Matthew Clark, Kabir Gogia,
  Long Cheng, Ben Christensen, Alex Gartrell, Maxim Khutornenko, Sachin
  Kulkarni, Marcin Pawlowski, Tuomas Pelkonen, Andre Rodrigues, Rounak
  Tibrewal, Vaishnavi Venkatesan, and Peter Zhang.
\newblock Twine: A uniﬁed cluster management system for shared
  infrastructure.
\newblock In {\em {OSDI} 20}, 2020.

\bibitem{terry_consistency-based_2013}
Douglas~B Terry, Vijayan Prabhakaran, Ramakrishna Kotla, Mahesh Balakrishnan,
  Marcos~K Aguilera, and Hussam Abu-Libdeh.
\newblock Consistency-based service level agreements for cloud storage.
\newblock In {\em Proceedings of the twenty-fourth ACM symposium on operating
  systems principles}, pages 309--324, 2013.

\bibitem{uluyol2020near}
Muhammed Uluyol, Anthony Huang, Ayush Goel, Mosharaf Chowdhury, and Harsha~V
  Madhyastha.
\newblock {Near-Optimal Latency Versus Cost Tradeoffs in Geo-Distributed
  Storage}.
\newblock In {\em 17th USENIX Symposium on Networked Systems Design and
  Implementation (NSDI 20)}, pages 157--180, 2020.

\bibitem{uluyol_near-optimal_2020}
Muhammed Uluyol, Anthony Huang, Ayush Goel, Mosharaf Chowdhury, and Harsha~V.
  Madhyastha.
\newblock \{Near-Optimal\} latency versus cost tradeoffs in \{Geo-Distributed\}
  storage.
\newblock In {\em {NSDI} '20}, pages 157--180, 2020.

\bibitem{veeraraghavan2016kraken}
Kaushik Veeraraghavan, Justin Meza, David Chou, Wonho Kim, Sonia Margulis,
  Scott Michelson, Rajesh Nishtala, Daniel Obenshain, Dmitri Perelman, and
  Yee~Jiun Song.
\newblock Kraken: Leveraging live traffic tests to identify and resolve
  resource utilization bottlenecks in large scale web services.
\newblock In {\em 12th USENIX Symposium on Operating Systems Design and
  Implementation (OSDI 16)}, pages 635--651, 2016.

\bibitem{borg}
Abhishek Verma, Luis Pedrosa, Madhukar~R. Korupolu, David Oppenheimer, Eric
  Tune, and John Wilkes.
\newblock Large-scale cluster management at {Google} with {Borg}.
\newblock In {\em Proceedings of the European Conference on Computer Systems
  (EuroSys)}, 2015.

\bibitem{viswanathan_clarinet_nodate}
Raajay Viswanathan, Ganesh Ananthanarayanan, and Aditya Akella.
\newblock $\{$CLARINET$\}$:$\{$WAN-Aware$\}$ optimization for analytics
  queries.
\newblock In {\em 12th USENIX Symposium on Operating Systems Design and
  Implementation (OSDI 16)}, pages 435--450, 2016.

\bibitem{wu_spanstore_2013}
Zhe Wu, Michael Butkiewicz, Dorian Perkins, Ethan Katz-Bassett, and Harsha~V
  Madhyastha.
\newblock Spanstore: Cost-effective geo-replicated storage spanning multiple
  cloud services.
\newblock In {\em Proceedings of the Twenty-Fourth ACM Symposium on Operating
  Systems Principles}, pages 292--308, 2013.

\bibitem{wu2013spanstore}
Zhe Wu, Michael Butkiewicz, Dorian Perkins, Ethan Katz-Bassett, and Harsha~V
  Madhyastha.
\newblock Spanstore: Cost-effective geo-replicated storage spanning multiple
  cloud services.
\newblock In {\em Proceedings of the Twenty-Fourth ACM Symposium on Operating
  Systems Principles}, pages 292--308, 2013.

\bibitem{xu2013joint}
Hong Xu and Baochun Li.
\newblock Joint request mapping and response routing for geo-distributed cloud
  services.
\newblock In {\em 2013 Proceedings IEEE INFOCOM}, pages 854--862. IEEE, 2013.

\bibitem{yang2015cost}
Lei Yang, Jiannong Cao, Guanqing Liang, and Xu~Han.
\newblock Cost aware service placement and load dispatching in mobile cloud
  systems.
\newblock {\em IEEE Transactions on Computers}, 65(5):1440--1452, 2015.

\bibitem{you_ship_2021}
Jie You, Jingfeng Wu, Xin Jin, and Mosharaf Chowdhury.
\newblock Ship compute or ship data? why not both?
\newblock In {\em 18th USENIX Symposium on Networked Systems Design and
  Implementation (NSDI 21)}, pages 633--651, 2021.

\end{thebibliography}

\appendix
\newpage

\section*{Appendix: GSP's Formulation of the Optimization Problem} \label{APEX:FullFormulation}

GSP formulates resource allocation as a constrained optimization problem, which it solves using Rebalancer\cite{rebalancer}. In this appendix, we elaborate on the high-level problem formulation described in the design section (Section~\ref{SEC:DESIGN}). Specifically, we detail the formulation’s inputs, outputs, optimization objectives, and constraints. To aid understanding, we first present a simplified version of the problem formulation, followed by extensions that address the various complex challenges encountered in production.

\para{Inputs.} \cref{tab:formulation:inputs} shows all the input variables. As discussed in \cref{SS:Design:Backends}, \sys continuously collects RPS data, which is used to populate the $\mathrm{Throughput}$ set. Specifically, $(t, c) \notin \mathrm{Throughput}$ means that tenant~$t$ cannot be served by container type~$c$.

\begin{table}[H]
\centering
\resizebox{\columnwidth}{!}{
\begin{tabular}{| l | l | }
\hline
\textbf{Variables} & \textbf{Explanation} \\
\hline
$T$ & The set of all tenants. \\ \hline
$C$ & The set of all container types. \\ \hline
$R$ & The set of all regions. \\ \hline
$L$ & The set of all request labels. \\ \hline
$S$ & \begin{tabular}[l]{@{}l@{}} The set of all static resources, e.g., SSD or \\ HDD storage space.\end{tabular} \\ \hline
$\mathrm{Latency(X,Y)} $ & The latency between two regions $X,Y\in R$. \\ \hline
$\mathrm{CntrSupply}(c,r)$ 
& Total usable containers of type 
$c$ in region $r$. \\ \hline
$\mathrm{StaticSupply}(s,r))$ 
& Total static resource 
$s \in S$ in region $r$. \\ \hline
$\mathrm{Throughput} (t, c)$  
& RPS provided by container $c$ for tenant $t$. \\ \hline
$\mathrm{CntrCost} (c)$ & Hardware cost for deploying container-type $c$. \\ \hline
$\mathrm{StaticUse} (t,r, s) $ & \begin{tabular}[l]{@{}l@{}} Amount of static resource $s$ needed for \\ deploying tenant $t$ in region $r$. \end{tabular}\\  \hline
$\mathrm{StaticCost}(r,s)$ & \begin{tabular}[l]{@{}l@{}} Hardware cost for using one unit of \\ static resource $s$ in region $r$. \end{tabular} \\ \hline
$\mathrm{Demand}(t,l,r) $ & \begin{tabular}[l]{@{}l@{}}Total requests for tenant $t$ from region $r$ with\\ label $l$.\end{tabular}\\  \hline
$\mathrm{RPCLatencySLO} (t,l)$ & \begin{tabular}[l]{@{}l@{}}Max allowed latency when responding to an \\ $l$-labeled request for tenant $t$.\end{tabular}\\  \hline
$\mathrm{RPCLatencySLOInDR}(t,l)$ & \begin{tabular}[l]{@{}l@{}}Max allowed latency when responding to an \\ $l$-labeled  request for tenant $t$ during a disaster.\end{tabular}\\  \hline
$\mathrm{MaxCntrChg}(t)$ & \begin{tabular}[l]{@{}l@{}}Max allowed number of global changes in \\ adding or removing containers for tenant $t$.\end{tabular}\\  \hline
$\mathrm{NetUse}(t,l)$ & 
\begin{tabular}[l]{@{}l@{}} Average Network bandwidth usage when \\ processing an $l$-labeled request for tenant $t$.\end{tabular} \\ \hline
$\mathrm{NetCost}(r_1,r_2)$ & 
\begin{tabular}[l]{@{}l@{}} Network cost of using one unit of network \\ bandwidth between regions $r_1$ and $r_2$.\end{tabular} \\ \hline
\end{tabular}
}
\caption{Definitionof all input variables.}
\label{tab:formulation:inputs}
\end{table}

\para{Outputs.} Solving the problem produces two outputs: 
\begin{equation*}
    \mathrm{Containers}(t, c ,r) \rightarrow (0,) ~| t \in T, c\in C, r\in R
\end{equation*}
\begin{align*}
    \mathrm{RoutingRatio}:(t, l,\mathrm{src}_\mathrm{region}, \mathrm{serv}_{\mathrm{region}}) \rightarrow [0,1.0] \\
    |~ t \in T ,l \in  L, \mathrm{src}_{\mathrm{region}}, \mathrm{serv}_{\mathrm{region}} \in R
\end{align*}

The  ``$\mathrm{Containers}$'' output represents container allocation for each container type in each region. For example, $(t,c,r)\rightarrow 2$ means that two containers for tenant $t$ will be placed in region $r$.

The ``$\mathrm{RoutingRatio}$'' output represents the fraction of RPC traffic from the source region ($\mathrm{src}_{\mathrm{region}}$) that should be routed to the serving region ($\mathrm{serv}_{\mathrm{region}}$). For example, $\mathrm{RoutingRatio}(t,l,r_1, r_1)=x\%$ means that $x\%$ of $l$-labeled requests for tenant $t$ from region $r_1$ will be served locally within region $r_1$.

\para{Objective.} The main optimization objective is to minimize the hardware cost of containers deployed across all regions:
\begin{equation*}
    \text{Minimize} \sum\limits_{t \in T, c\in C, r\in R} \mathrm{Containers}(t, c ,r) \times \mathrm{CntrCost}(c)
\end{equation*}

\para{Constraints.} The solution must adhere to the capacity, quota, and sufficiency constraints.

The regional capacity constraint ensures that allocated containers for each type do not exceed the available capacity in any given region:
\begin{equation*}
    \forall r\in R, c\in C : \\
        \sum\limits_{t \in T} \mathrm{Containers}(t, c ,r) \leq CntrSupply(c, r)
\end{equation*}

To ensure that all RPC demands are satisfied, the following three sufficiency constraints must be met for each tenant~($\forall t\in T$).

The global sufficiency constraint ensures that the set of containers allocated globally for tenant $t$ is sufficient to serve its total demand:
\begin{align*}
\sum\limits_{t \in T, c \in C, r \in R}{\mathrm{Containers(t, c ,r) \times Throughput}(t, c) } &\geq \\
\sum\limits_{t \in T, l \in L, r \in R}{\mathrm{Demand}(t, l, r)}&
\end{align*}

The regional sufficiency constraint ensures that each region's allocated containers are sufficient to serve all incoming traffic for each tenant:
\begin{align*}
 & \forall r\in R, \forall t\in T :           \\
 & \sum\limits_{c \in C}{Containers(t, c ,r) \times \mathrm{Throughput}(t, c) } \geq \\
   &\sum\limits_{\mathrm{src}_\mathrm{region} \in R, l \in L}{\mathrm{Demand}(t, l, r)\times \mathrm{RoutingRatio} (t,l,\mathrm{src}_\mathrm{region}, r)}
\end{align*}

The latency constraint ensures that the latency SLO is met:
\begin{align*}
\forall (t,l,src,dst)& \in RoutingRatio : \\
& Latency(src,dst) \leq RPCLatencySLO(t,l)
\end{align*}

The fulfillment constraint ensures that no traffic originating from any source region is dropped:
\begin{align*}
\forall src \in R, t \in T, l \in L:
\sum\limits_{dst \in R} { \mathrm{RoutingRatio}(t,l,src, dst) } =1
\end{align*}

\para{Static resources.} 
Processing some service requests requires the so-called \emph{static resource} (e.g., SSD or HDD storage space), the amount of which is not proportional to the request rate but instead is a fixed amount required to serve all requests. The regional static resource capacity constraint, which is similar to the regional container capacity constraint, ensures that allocated static resources do not exceed the available capacity in any given region:
\begin{equation*}
    \forall r\in R, s\in S : \\
         \sum\limits_{t \in T} \mathrm{StaticUse}(t,r,s) \leq \mathrm{StaticSupply}(s, r)
\end{equation*}

\para{Limiting container moves.} 
To ensure a stable environment for continuous operation in production, the churn-limiting constraint enforces that the number of changes made when adding or removing containers does not exceed a specified threshold:
\begin{align*}
    \forall t\in T:
         & \sum\limits_{c \in C, r \in R} |\mathrm{Containers}^{new}(t, c, r) - \mathrm{Containers}^{old}(t, c, r)|   \\
         & \;\;\;\; \; \; \; \; \; \; \leq  \mathrm{MaxCntrChg}(t) &
\end{align*}
where $\mathrm{Containers}^{old}$ and $\mathrm{Containers}^{new}$ denote the current and new container allocations, respectively.

\para{Disaster readiness (DR) preparation.} To prepare for disaster, operators can set a target occupancy level (e.g., 80\%) for both container resources and static resources, with the remaining capacity reserved as the DR buffer. Ensuring sufficient DR buffers is treated as a soft constraint.

For each region, GSP pre-computes a DR plan assuming the region fails. The DR plan includes the optimization outputs ($\mathrm{RoutingRatio}$
and $\mathrm{Containers}$) under such a scenario. Computing the DR plan adheres to all constraints described above, but uses the relaxed latency SLO (\textit{RPCLatencySLOInDR}) instead of the original latency SLO (\textit{RPCLatencySLO}). Additionally, \sys adds a secondary optimization goal when computing the DR plan: to minimize the average number of tenants placed in each region, so that in a DR scenario, the fleet would require fewer changes to reach a stable state.

Some services utilize a primary-secondary architecture. For example, in a replicated MySQL database, only the primary replica can process write operations, while multiple secondary replicas handle read operations. For these services, DR plans include predetermined placements for both primary and secondary replicas. This allows for the immediate execution of changes following a disaster. During a DR event, if the primary replica fails, only an existing secondary can be promoted to primary. Waiting to add a new primary replica is not preferred, as creating a new replica often requires data transfer, which is time-consuming and could delay recovery.

\para{Data sovereignty.} To enforce data sovereignty rules, assume that certain data for a tenant $t$ may only reside in a specific subset of regions, denoted as $\mathrm{R_s}(t)=\{rs_1,rs_2,...rs_e\}$. \sys not only enforces data placement, but also ensures that RPC requests for retrieving this data can occur only among those regions and are disallowed with any other regions. \sys introduces the following region-restricting constraint:
\begin{align*}
&\forall t \in T, \; c \in C, \; l \in L, \; r_1\notin R_s(t) \wedge r_2 \in R_s(t) : \\ 
& Containers(t, c ,r_1) = 0 \; \wedge \; \mathrm{RoutingRatio}(t, l,r_1, r_2)=0 
\end{align*}

\para{Reducing cross-region network traffic.}
To reduce network traffic, GSP extends the optimize objective as follows:
\begin{align*}
\mathrm{Minimize} &  \\
& \sum\limits_{t \in T, c\in C, r\in R} \mathrm{Containers}(t, c ,r) \times \mathrm{CntrCost}(c) \; + \\
&\sum\limits_{t \in T, r \in R, s \in S} \mathrm{StaticUse}(t,s) \times \mathrm{StaticCost}(r,s) \; + \\
&\sum\limits_{t \in T, r_1\in R, r_2 \in R, l \in L} \Big[ \mathrm{Demand}(t,r_1,l) \times \\
& \qquad \qquad \qquad \qquad \mathrm{RoutingRatio}(t,l,r_1,r_2) \times  \\
& \qquad \qquad \qquad \qquad \mathrm{NetUse}(t,l)  \times \\
& \qquad \qquad \qquad \qquad \mathrm{NetCost}(r_1,r_2) \big]\\
\end{align*}
In the expression above, the first term represents the cost of containers, the second term represents the cost of static resources, and the third term represents the network cost.

\end{document}